\documentclass[journal, onecolumn]{IEEEtran}
\usepackage{epsfig}
\usepackage{times}
\usepackage{float}
\usepackage{afterpage}
\usepackage{amsmath}
\usepackage{amstext}
\usepackage{amssymb,bm}
\usepackage{latexsym}
\usepackage{color}
\usepackage{graphicx}
\usepackage{amsmath}
\usepackage{amsthm}
\usepackage{graphicx}

\usepackage{subfigure}
\usepackage{booktabs}
\usepackage{multicol}
\usepackage{lipsum}
\usepackage{dblfloatfix}
\usepackage{mathrsfs}
\usepackage[textsize=tiny]{todonotes}
\allowdisplaybreaks

\usepackage{cite}
\usepackage{tikz}
\usepackage{pgfplots}
\pgfplotsset{compat=1.12}

\pgfplotsset{compat=1.18}
\usetikzlibrary{arrows.meta,positioning,fit,backgrounds,calc}

\newcommand{\rmd}{\mathrm{d}}
\newcommand{\bbE}{\mathbb{E}}\newcommand{\rme}{\mathrm{e}}

\newcommand{\rmi}{\mathrm{i}}

\newcommand{\bbP}{\mathbb{P}}

\newcommand{\bbR}{\mathbb{R}}

\newcommand{\sfD}{\mathsf{D}}

\newcommand{\cD}{\mathcal{D}}
\newcommand{\cE}{\mathcal{E}}

\newcommand{\cN}{\mathcal{N}}

\newtheoremstyle{mystyle}
{}
{}
{\itshape}
{}
{\bfseries}
{}
{.5em}
{}

\newtheoremstyle{remark}
{}
{}
{}
{}
{\itshape}
{}
{.5em}
{}

\makeatletter
\def\thmhead@plain#1#2#3{%
	\thmname{#1}\thmnumber{\@ifnotempty{#1}{ }\@upn{#2.}}%
	\thmnote{ \small\textsf{\the\thm@notefont\textit{#3}.}}}
\let\thmhead\thmhead@plain
\makeatother

\theoremstyle{mystyle}
\newtheorem{theorem}{Theorem}
\theoremstyle{mystyle}
\newtheorem{lemma}{Lemma}
\theoremstyle{mystyle}
\newtheorem{prop}{Proposition}
\theoremstyle{mystyle}
\newtheorem{corollary}{Corollary}
\theoremstyle{mystyle}
\newtheorem{definition}{Definition}
\theoremstyle{remark}
\newtheorem{rem}{Remark}
\theoremstyle{mystyle}
\theoremstyle{mystyle}
\theoremstyle{mystyle}
\theoremstyle{discussion}
\theoremstyle{mystyle}
\theoremstyle{mystyle}

\DeclareMathOperator{\Var}{Var}

\DeclareMathOperator{\Tr}{Tr}

\DeclareMathOperator{\supp}{supp}

\usepackage{enumitem}

\begin{document}

\title{
An $A^{4/3}$ Lower Bound on the Support Cardinality of the Amplitude-Constrained AWGN Channel}

\author{I Made Tristan Hope Firdaus, Luca~Barletta,~\IEEEmembership{Member,~IEEE,} and Alex~Dytso,~\IEEEmembership{Senior Member,~IEEE}
        \thanks{I Made Tristan Hope Firdaus is an independent researcher, Bali, Indonesia (email: madetristanfirdaus@gmail.com).}
\thanks{Luca Barletta is with the Dipartimento di Elettronica, Informazione e Bioingegneria, Politecnico di Milano, 20133 Milano, Italy (e-mail: luca.barletta@polimi.it).}
\thanks{
Alex Dytso is with Qualcomm Flarion Technology, Inc., Bridgewater, NJ 08807, USA (e-mail: odytso2@gmail.com).}
}

\maketitle

\begin{abstract}
We study the amplitude-constrained additive white Gaussian
noise (AWGN) channel. It is well known that the
capacity-achieving input distribution (CAID) for this channel is
discrete with finitely many support points. The best
previously known lower and upper bounds on the cardinality
of the support of the CAID are of orders $A\sqrt{\log A}$ and $A^2$,
respectively, where $A$ denotes the amplitude constraint.
In this work, we establish a new lower bound of order
$A^{4/3}$, providing a rigorous lower bound consistent
with previously reported numerical and heuristic results.

To obtain this result, we first show that the
capacity-achieving output density is exponentially close to
a constant in the interior of $[-A,A]$, in a suitable
weighted quadratic sense. We then develop two approaches
to exploit the local flatness of the output density.
The first approach relies on the spectral properties of
localized Toeplitz moment matrices and establishes lower
bounds on the number of support points of the input
distribution within individual intervals. The second
approach relies on Gaussian deconvolution and establishes
upper bounds on the individual probability masses of the
CAID. Both approaches yield the same asymptotic lower
bound, including the same multiplicative constant.
In particular, we establish that the cardinality of the support of the CAID grows at least as fast as $A^{4/3}$.
 A preliminary version of the manuscript was developed with the aid of artificial 
intelligence (AI); we discuss the extent of its use and the 
subsequent contributions of the authors in a separate statement.
\end{abstract}

\begin{IEEEkeywords}
Amplitude-constrained AWGN channel, capacity-achieving input 
distribution, support cardinality, Gaussian mixtures, 
Gaussian deconvolution, Toeplitz moment matrices.
\end{IEEEkeywords}

\section{Introduction}\label{sec:intro}

We consider an additive white Gaussian noise (AWGN) channel subject to a peak-power constraint. The
channel output is given by
\begin{equation}\label{eq:channel}
Y = X + Z,
\end{equation}
where the input random variable $X$ satisfies the constraint $|X| \le A$ almost surely (a.s.), and $Z$ is a standard normal random
variable independent of $X$.
The capacity under the amplitude constraint is
\begin{equation}\label{eq:cap_def}
C(A) := \max_{P_X:\:X \in [-A,A]} I(X;Y).
\end{equation}
We denote by $X^\star$ a capacity-achieving
input random variable and by $Y^\star$ the corresponding induced output random variable. In general, both the
exact value of the capacity $C(A)$ and the precise structure of the capacity-achieving input distribution (CAID) $P_{X^\star}$ remain unknown.  

In \cite{smith1969Thesis,smith1971information}, it was shown that $X^\star$ is a discrete random variable with finitely many support points. In this work, we study the cardinality of the support of the CAID and establish a new lower bound on this quantity as a function of $A$.
In addition, we study the structure of the optimal output distribution. In particular, we show that the probability density function (pdf) of $Y^\star$ is exponentially close to a constant in the interior of $[-A,A]$, in a suitable weighted quadratic sense.

\subsection{Past Results}

The capacity problem in \eqref{eq:cap_def} was first
studied by Shannon \cite{Shannon:1948}, who established
the first upper and lower bounds on the capacity and
characterized its asymptotic behavior in the low-SNR
regime. Further progress on the structure of the
CAID was made by Smith
\cite{smith1969Thesis,smith1971information}, who showed
that it is unique,
symmetric about the origin, and that its support
contains the points $\pm A$.

The structure of the support of the CAID was further investigated by Sharma and
Shamai \cite{sharma2010transition}. In particular, they
characterized the regime in which a binary input is
capacity achieving and studied the transition from
a binary to a ternary input. Based on their numerical
investigations, they conjectured that the cardinality
of the support is a nondecreasing function of $A$,
that it increases by at most one point at each
transition, and that new support points originate
at zero.

Despite the fact that the discreteness of the
CAID has been known for
over five decades, relatively little is known about
the scaling of its support cardinality with $A$.
In \cite{GaussianBoundsCard}, upper and lower bounds
on the cardinality of the support of orders $A^2$
and $A$, respectively, were established.
The upper bound was obtained by combining Karlin's
oscillation theorem~\cite{KarlinBook1968,karlin1957polya} with complex-analytic techniques
for counting zeros of analytic functions.
The lower bound, on the other hand, followed from
the fact that the mutual information is upper-bounded
by the logarithm of the cardinality of the input
support. Based on these bounds and numerical evidence,
the authors of \cite{GaussianBoundsCard} conjectured
that the cardinality of the support scales linearly
with $A$.

Several other scaling laws have been proposed in
the literature. In his doctoral dissertation, Zhang
\cite{zhang1994discrete} studied the asymptotic behavior
of the CAID, and his
analysis suggested a scaling of order $A\sqrt{\log A}$.
Subsequently, based on numerical investigations,
Mattingly et al.~\cite{mattingly2018maximizing}
suggested a scaling of order $A^{4/3}$.
A heuristic argument in support of this scaling
was later provided by Abbott and Machta
\cite{abbott2019scaling}. 

More recently, Wang et al.~
\cite{improvedBoundsGaussianAmplitude} established a new
lower bound on the cardinality of the support of
order $A\sqrt{\log A}$, thereby disproving the
conjecture of linear scaling made in
\cite{GaussianBoundsCard}.
Thus, prior to this work, the best known asymptotic
bounds on the cardinality of the support were of
the form
\begin{equation}
    c_{\ell}A\sqrt{\log A}
    \le|\supp(P_{X^\star})|
    \le c_uA^2,
\end{equation}
for some positive constants $c_{\ell}$ and $c_u$
and all sufficiently large $A$.   The technique introduced in~\cite{improvedBoundsGaussianAmplitude} has also recently been shown to extend to the binomial channel in \cite{favano2026binomialchannelcapacityoptimal}.  One of the main contributions of this work is to
improve the lower bound to one of order $A^{4/3}$,
thus providing a rigorous lower bound consistent
with the scaling law suggested in
\cite{mattingly2018maximizing,abbott2019scaling}.

In \cite{barletta2026support}, the authors studied
the minimum support size $K_\varepsilon(A)$ of a discrete input distribution required
to achieve capacity within a gap of $\varepsilon$.
In particular, it was shown that, for any fixed
$\beta\ge1$,
\begin{equation}
    K_{A^{-\beta}}(A)
    =\Theta(A\sqrt{\log A}).
\end{equation}
For an exponentially decaying capacity gap,
the authors established that
\begin{equation}
    c_\ell A\sqrt{\log A}
    \le K_{\rme^{-A}}(A)
    \le c_u A^{3/2},
\end{equation}
for some positive constants $c_\ell$ and $c_u$
and all sufficiently large $A$.
These results suggest that the different scaling
laws reported in numerical studies may, in part,
be attributed to different levels of numerical
accuracy.

Another line of work that is closely related to ours
concerns the structure of the optimal output
distribution. In particular, Zhang
\cite[Thm.~4.16]{zhang1994discrete} showed that
\begin{equation}
    \lim_{A\to\infty}
    \sup_{|y|\le B}
    |2Af_{Y^\star}(y)-1|=0,
\end{equation}
where $B=B(A)\in(0,A)$ is such that $A-B\to\infty$.
In other words, the optimal output pdf becomes
asymptotically flat in the interior of $[-A,A]$.
More recently, in
\cite[Lemma~4]{improvedBoundsGaussianAmplitude}, the authors
established that
\begin{equation}
    \sfD(P_{U+Z}\|P_{Y^\star})
    \le\sqrt{\frac{\pi\rme}{2}}\frac{1}{A},
\end{equation}
where $U$ is uniformly distributed on $[-A,A]$
and is independent of $Z$.
In this work, we further quantify the flatness
of the optimal output pdf by establishing an
exponentially decaying approximation error in
the interior of $[-A,A]$.

Our work is also closely related to the problem
of best approximation of probability distributions
by finite Gaussian mixtures; see
\cite{BestApporximationGaussianMixture} and the
references therein.
Indeed, the approach in
\cite{improvedBoundsGaussianAmplitude} relies on a connection
between the cardinality of the support of the
input distribution and how well the uniform
distribution can be approximated by a finite
mixture of wrapped Gaussian distributions.
In contrast, in this work, we develop a local
version of this approximation problem.
This allows us to translate the local flatness
of the optimal output pdf into lower bounds on
the number of support points of the optimal
input distribution within individual intervals.

\begin{figure}
\centering
\input{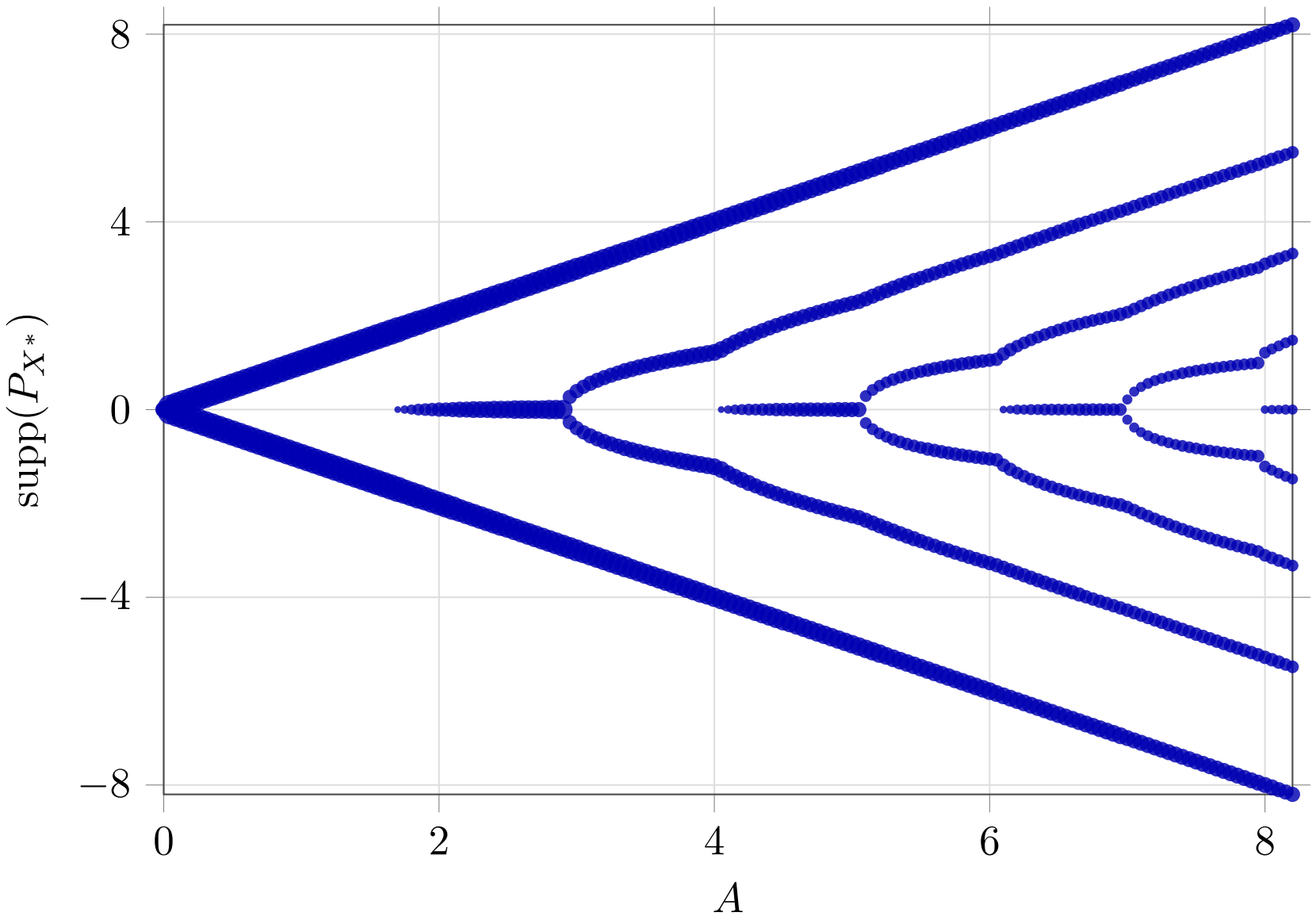}
\caption{Evolution of $\supp(P_{X^\star})$ as a function of $A$.  Each marker's size is proportional to its probability mass.}
\label{fig:pmf_evo}
\end{figure}

There has also been recent activity in understanding how the support of $P_{X^\star}$ evolves with $A$. Fig.~\ref{fig:pmf_evo} shows how the support evolves as $A$ increases. In particular, in \cite{barletta2026evolutioncapacityachievinginputsupport},
it was shown that every nonzero support point is
locally stable with respect to changes in $A$ and
that all local changes in the support cardinality
are confined to the origin. In particular, letting
$K(A)$ denote the support cardinality, for every
$A_0>0$ and all $A$ sufficiently close to $A_0$,
\begin{equation}
    K(A_0)\le K(A)\le K(A_0)+1.
\end{equation}
These results partially resolve the conjectures in
\cite{sharma2010transition}, although the monotonicity
of $K(A)$ remains an open problem.

\subsection{Outline and Contributions}
\begin{figure}[t]
\centering
\resizebox{0.93\linewidth}{!}{%
\begin{tikzpicture}[
    font=\small,
    base/.style={draw, rounded corners=2pt, align=center,
        inner sep=4pt, line width=0.6pt, minimum height=8mm},
    aux/.style={base, fill=gray!6, text width=5.8cm},
    common/.style={base, fill=gray!6, text width=9.8cm},
    central/.style={base, draw=blue!65!black, fill=blue!7,
        line width=0.9pt, text width=5.8cm},
    first/.style={base, draw=blue!65!black, fill=blue!5,
        text width=4.25cm},
    second/.style={base, draw=green!45!black, fill=green!5,
        text width=4.25cm},
    result/.style={base, fill=gray!12, line width=0.9pt,
        text width=9.8cm},
    arrow/.style={-{Latex[length=2mm]}, line width=0.65pt,
        shorten >=1pt, shorten <=1pt, rounded corners=1.5pt},
    arrowI/.style={arrow, draw=blue!65!black},
    arrowII/.style={arrow, draw=green!45!black}
]
\node[aux, minimum height=13mm] (prelim) at (-3.3,0) {
    \textbf{Lemmas~\ref{lem:KKT}--\ref{lem:capacity_bounds}}\\
    KKT conditions, output pdf properties,\\
    comparison inequalities, capacity bounds
};
\node[aux, minimum height=13mm] (commutator) at (3.3,0) {
    \textbf{Lemma~\ref{lem:Gaussian_commutator}}\\
    Gaussian commutator bound\\[-1pt]
    $\Lambda^{3/2}/A$
};
\node[fit=(prelim)(commutator), inner sep=0pt, outer sep=0pt] (toprow) {};
\node[common, below=8mm of toprow] (technical) {
    \textbf{Lemmas~\ref{lem:weighted_approximation}
    and~\ref{lem:commutator_bound}}\\
    Weighted approximation error decomposition and commutator estimate
};
\node[common, below=8mm of technical] (weighted) {
    \textbf{Lemma~\ref{lem:exponential_weight}}\\
    Weighted approximation bound on $\cE(\chi_\Lambda)$; choose $\Lambda=\alpha A^{2/3}$
};
\node[central, minimum height=20mm, below=9mm of weighted] (flatness) {
    \textbf{Theorem~\ref{thm:exponential_approximation}}\\
    Exponential output flatness\\[1pt]
    $\int_{-A}^{A}\chi_A(y)
    (f_{Y^\star}(y)-c^\star)^2\rmd y
    \le K_\alpha(c^\star)^2$\\[1pt]
    $\chi_A(y)=\rme^{\alpha A^{2/3}(1-y^2/A^2)}$
};
\node[first, minimum height=20mm, anchor=north] (counting)
    at ([xshift=-5.8cm]flatness.north) {
    \textbf{Local atom counting principle}\\
    Lemmas~\ref{lem:spectral} and~\ref{lem:moment_properties}\\
    Propositions~\ref{prop:local_atom_count} and~\ref{prop:three_term_bound}\\
    Corollary~\ref{cor:local_best_approximation}
};
\node[second, minimum height=20mm, anchor=north] (deconvolution)
    at ([xshift=5.8cm]flatness.north) {
    \textbf{Lemma~\ref{lem:Gaussian_deconvolution}}\\
    Gaussian deconvolution bound\\[2pt]
    Small $\|f_Y-a_0\|_{2,[t-r,t+r]}$\\
implies small $P_X(\{t\})$
};
\node[fit=(counting)(flatness)(deconvolution),
    inner sep=0pt, outer sep=0pt] (toolrow) {};
\coordinate (nextrowY) at ([yshift=-12mm]toolrow.south);
\coordinate (nextrow) at (flatness.center |- nextrowY);
\node[first, minimum height=20mm, anchor=north] (localcard)
    at ([xshift=-5.8cm]nextrow) {
    \textbf{Theorem~\ref{thm:local_cardinality_bound}}\\
    Local cardinality lower bound\\[2pt]
    $\displaystyle |\supp(P_{X^\star})\cap W_i|
    \ge\frac{\sqrt{\beta}}{\pi}A\sqrt{u_i}$
};
\node[second, minimum height=20mm, anchor=north] (uniformity)
    at ([xshift=0cm]nextrow) {
    \textbf{Lemma~\ref{lem:asymptotic_uniformity}}\\
    Asymptotic uniformity\\[2pt]
    $\displaystyle\frac{X^\star}{A}\xrightarrow{d}U$
};
\node[second, minimum height=20mm, anchor=north] (mass)
    at ([xshift=5.8cm]nextrow) {
    \textbf{Proposition~\ref{prop:local_probability_mass_bound}}\\
    Individual mass upper bound\\[1pt]
    $P_{X^\star}(\{t\})\le
    O \left( \frac{1 }{ A^{4/3} \sqrt{ 1-\frac{t^2}{A^2}    }} \right)$\\[1pt]
};
\node[fit=(localcard)(uniformity)(mass),
    inner sep=0pt, outer sep=0pt] (consequencerow) {};
\coordinate (proofrowY) at ([yshift=-9mm]consequencerow.south);
\coordinate (proofrow) at (flatness.center |- proofrowY);
\node[first, text width=5.2cm, minimum height=13mm, anchor=north]
    (proofone) at ([xshift=-4.2cm]proofrow) {
    \textbf{Approach I}\\
    Sum local cardinality bounds;\\
    Riemann sum (Lemma~\ref{lem:riemann_sum_lower_bound})
};
\node[second, text width=7.2cm, minimum height=13mm, anchor=north]
    (prooftwo) at ([xshift=2.9cm]proofrow) {
    \textbf{Approach II}\\
    Sum probability mass bounds\\
    and use asymptotic uniformity
};
\node[fit=(proofone)(prooftwo), inner sep=0pt, outer sep=0pt] (approachrow) {};
\coordinate (resultrow) at ([yshift=-9mm]approachrow.south);
\node[result, anchor=north] (main)
    at (weighted.center |- resultrow) {
    \textbf{Theorem~\ref{thm:main}}\\
    Lower bound on the support cardinality\\[2pt]
    $\displaystyle\liminf_{A\to\infty}
    \frac{|\supp(P_{X^\star})|}{A^{4/3}}
    \ge\frac14\left(\frac{c_1}{4c_2}\right)^{1/6}$
};
\draw[arrow] (prelim.south) -- (prelim.south |- technical.north);
\draw[arrow] (commutator.south) -- (commutator.south |- technical.north);
\draw[arrow] (technical.south) -- (weighted.north);
\draw[arrow] (weighted.south) -- (flatness.north);

\coordinate (branchY) at ($(toolrow.south)!0.5!(nextrow)$);
\coordinate (leftOut) at ([xshift=-1.65cm]flatness.south);
\coordinate (rightOut) at ([xshift=1.65cm]flatness.south);
\coordinate (leftIn) at ([xshift=1.15cm]localcard.north);
\coordinate (rightIn) at ([xshift=-1.15cm]mass.north);

\draw[arrowI] (counting.south) -- (localcard.north);
\draw[arrowI] (leftOut) -- (leftOut |- branchY) -| (leftIn);
\draw[arrowII] (flatness.south) -- (uniformity.north);
\draw[arrowII] (rightOut) -- (rightOut |- branchY) -| (rightIn);
\draw[arrowII] (deconvolution.south) -- (mass.north);

\draw[arrowI] (localcard.south) -- (localcard.south |- proofone.north);
\draw[arrowII] (uniformity.south) -- (uniformity.south |- prooftwo.north);
\draw[arrowII] (mass.south) -- (mass.south |- prooftwo.north);

\draw[arrowI] (proofone.south) -- (proofone.south |- main.north);
\draw[arrowII] (prooftwo.south) -- (prooftwo.south |- main.north);
\end{tikzpicture}%
}
\caption{Overview of the two proofs of Theorem~\ref{thm:main}.
Both approaches rely on the exponential flatness of the optimal
output pdf. The first uses local cardinality bounds, whereas the
second uses individual probability mass bounds and asymptotic
uniformity. Some ancillary dependencies are omitted for clarity.}
\label{fig:proof_flow}
\end{figure}
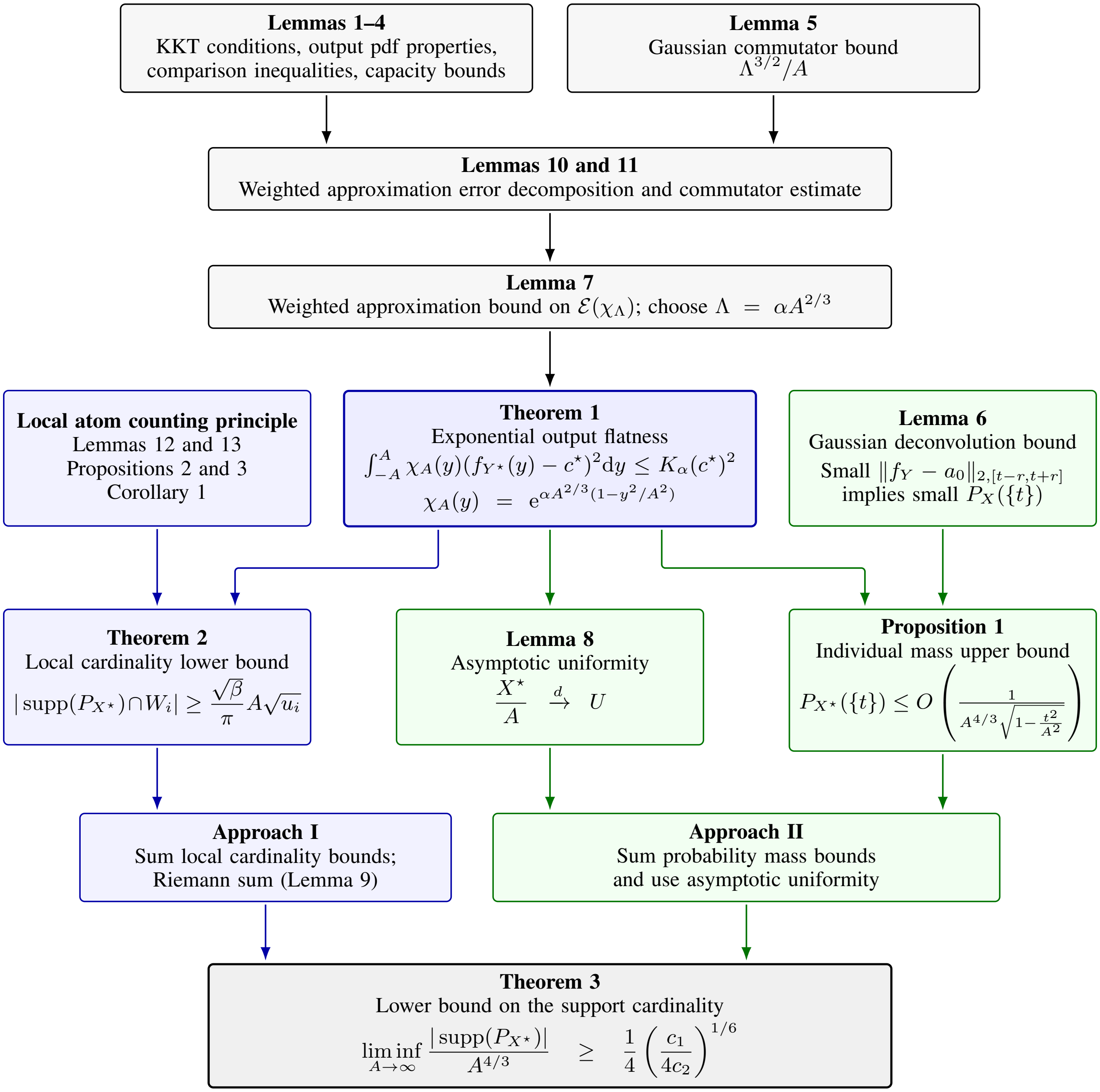

The paper outline and contributions are as follows:
\begin{itemize}
    \item Section~\ref{sec:ancillary_results} is dedicated
    to preliminary and ancillary results. In particular,
    \begin{itemize}
        \item In Section~\ref{sec:KKT_conditions},
        Lemma~\ref{lem:KKT} reviews the KKT conditions
        for the CAID.

        \item In Section~\ref{sec:Output_PDF},
        Lemma~\ref{lem:properties_optimal_output}
        establishes several properties of the optimal
        output pdf, including lower and upper bounds
        on $f_{Y^\star}$ and its tails. Moreover,
        Lemma~\ref{lem:comparison_inequalities}
        establishes a connection between the KKT
        conditions and the quadratic approximation
        error of the optimal output pdf.

        \item In Section~\ref{sec:capacity_bounds},
        we review known upper and lower bounds on
        the capacity and their implications for
        the quantity $c^\star=\rme^{-h(Y^\star)}$.

        \item In Section~\ref{sec:weighted_gaussian_convolution},
        Lemma~\ref{lem:Gaussian_commutator} establishes
        a commutator bound for Gaussian convolution
        and multiplication by a family of exponential
        weight functions. This result is central to
        establishing the exponential flatness of
        the optimal output pdf.

        \item In Section~\ref{sec:Gaussian_deconvolution},
        Lemma~\ref{lem:Gaussian_deconvolution} establishes
        an upper bound on the probability mass
        $P_X(\{t\})$ in terms of how well the output pdf
        of a Gaussian channel approximates a constant
        in a neighborhood of $t$.
    \end{itemize}

    \item Section~\ref{sec:main_results} presents
    the four main contributions of this work:
    \begin{itemize}
        \item In Section~\ref{sec:exponential_flatness},
        we quantify how well the optimal output pdf
        $f_{Y^\star}$ approximates the constant $c^\star$.
        In particular,
        Theorem~\ref{thm:exponential_approximation}
        shows that, in a weighted quadratic sense,
        $f_{Y^\star}$ is exponentially close to
        this constant in the interior of $[-A,A]$.
        As a consequence,
        Lemma~\ref{lem:asymptotic_uniformity}
        shows that $X^\star/A$ converges in
        distribution to a uniform random variable
        on $[-1,1]$.

        \item In Section~\ref{sec:local_cardinality},
        Theorem~\ref{thm:local_cardinality_bound}
        establishes local lower bounds on the number
        of support points of $P_{X^\star}$ within
        individual intervals. These bounds characterize
        how the lower bound on the number of support
        points depends on the location of the interval.

        \item In Section~\ref{sec:probability_mass_bounds},
        Proposition~\ref{prop:local_probability_mass_bound}
        establishes upper bounds on the individual
        probability masses of the CAID. In particular,
        we show that the probability masses in any
        fixed fractional interior of $[-A,A]$ are
        at most of order $A^{-4/3}$.

        \item In Section~\ref{sec:lower_bound_A^{4/3}},
        Theorem~\ref{thm:main} establishes a new
        lower bound on the support cardinality of
        $P_{X^\star}$ of order $A^{4/3}$.
        We provide two proofs of this result.
        The first proof combines the local lower
        bounds on the number of support points,
        while the second proof combines the upper
        bounds on the individual probability masses
        with the asymptotic uniformity of the
        normalized optimal input. Both proofs yield
        the same asymptotic lower bound, including
        the same multiplicative constant.
    \end{itemize}

    \item Section~\ref{sec:optimal_output_approximation}
    develops the techniques needed to establish
    the exponential flatness of the optimal output
    distribution.

    \item Section~\ref{sec:Local_Atom_Counting_Princtiple}
    studies the problem of local best approximation
    by Gaussian mixtures. In particular, we develop
    a local atom counting principle based on the
    spectral properties of localized Toeplitz moment
    matrices. This principle is then used to prove
    Theorem~\ref{thm:local_cardinality_bound}.
    \item Section~\ref{sec:conclusion} concludes the paper. 
    \item Section~\ref{sec:AI_disclosure} provides an AI disclosure statement and a history of the development of this result.

\end{itemize}
Fig.~\ref{fig:proof_flow} illustrates the main
steps of the two proofs of Theorem~\ref{thm:main}
and the relationships between the intermediate
results. Both proofs rely on the exponential
flatness of the optimal output distribution but
exploit this property in different ways.

We conclude this section by introducing the notation
used throughout the paper.

\subsection{Notation}

Throughout the paper, deterministic scalar quantities are 
generally denoted by lowercase letters, random variables 
by uppercase letters, and matrices by uppercase letters.

We denote the distribution of a random variable $X$ by 
$P_X$ and, when it exists, its pdf by $f_X$. The support set of $P_X$ is denoted and 
defined as
\begin{align}
    \supp(P_X)
    = &\left\{x\in\bbR:\text{ for every open set }
    \cD\ni x,  \, \text{we have that }P_X(\cD)>0\right\}.
\end{align}
The notation $|\cdot|$, depending on the context, denotes 
either the absolute value, the complex modulus, or the 
cardinality of a set. For a set $\cD$, we denote its 
indicator function by $\mathbf{1}_{\cD}$ and its complement
by $\cD^c$. Moreover, we let $[x]_+=\max\{x,0\}$.

All logarithms are taken with base $\rme$. The differential
entropy of a random variable $X$ with pdf $f_X$ is defined as
\begin{equation}
    h(X)=-\int_{\bbR}f_X(x)\log f_X(x)\rmd x.
\end{equation}
The relative entropy between two probability distributions 
$P$ and $Q$ is defined as
\begin{equation}
    \sfD(P\|Q)
    =\int\log\frac{\rmd P}{\rmd Q}\rmd P,
\end{equation}
with the understanding that $\sfD(P\|Q)=\infty$ if $P$ 
is not absolutely continuous with respect to $Q$.
The mutual information between two random variables $X$ 
and $Y$ is denoted by $I(X;Y)$.

The pdf of a zero-mean Gaussian random variable with 
variance $s^2$ is denoted by
\begin{equation}
    \phi_s(x)=\frac{1}{\sqrt{2\pi s^2}}
    \rme^{-\frac{x^2}{2s^2}}.
\end{equation}
For the standard Gaussian distribution, we use the
notation $\phi(x)=\phi_1(x)$ and define the Gaussian
$Q$-function as
\begin{equation}
    Q(x)=\int_x^\infty\phi(t)\rmd t.
\end{equation}

For a finite signed measure $\mu$ on $\bbR$, we denote
its total variation measure by $|\mu|$ and define
its total variation (TV) norm as
\begin{equation}
    \|\mu\|_{\rm TV}
    =\sup_{\|f\|_\infty\le1}
    \left|\int_{\bbR}f(x)\rmd\mu(x)\right|,
\end{equation}
where the supremum is taken over all bounded measurable
real-valued functions $f$. For a measurable set $W\subseteq\bbR$ and $p\in[1,\infty)$,
we define the localized $L^p$ norm of a measurable
function $f$ as
\begin{equation}
    \|f\|_{p,W}
    =\left(\int_W|f(x)|^p\rmd x\right)^{1/p}.
\end{equation}
When $W=\bbR$, we simply write
$\|f\|_p=\|f\|_{p,\bbR}$.

For a matrix $T$, we denote its conjugate transpose, 
trace, and rank by $T^*$, $\Tr(T)$, and ${\rm rank}(T)$, 
respectively. The notation $T\succeq0$ indicates that $T$ 
is positive semidefinite. 
The $N\times N$ identity matrix is denoted by $I_N$.

Finally, unless stated otherwise, all asymptotic statements 
involving the notation $O(\cdot)$ and $o(\cdot)$ are with 
respect to $A\to\infty$. For two functions
$f(A)$ and $g(A)$, with $g(A)>0$ for all sufficiently
large $A$, we write
\begin{equation}
    f(A)=O(g(A))
\end{equation}
if there exist constants $C>0$ and $A_0>0$ such that
\begin{equation}
    |f(A)|\le Cg(A),\qquad A\ge A_0.
\end{equation}
Similarly, we write
\begin{equation}
    f(A)=o(g(A))
\end{equation}
if
\begin{equation}
    \lim_{A\to\infty}\frac{|f(A)|}{g(A)}=0.
\end{equation}
We write $f(A)=\Theta(g(A))$ if there exist constants
$c_1,c_2>0$ and $A_0>0$ such that
\begin{equation}
    c_1g(A)\le |f(A)|\le c_2g(A),
    \qquad A\ge A_0.
\end{equation}

\section{Ancillary Results}
\label{sec:ancillary_results}

In this section, we present some of the ancillary results needed in our proofs.

\subsection{KKT Conditions}
\label{sec:KKT_conditions}

In this section, we review properties of the optimal distributions.  A starting tool for this is the following set of KKT conditions \cite[Cor.~1]{smith1971information}, \cite[Thm.~10]{CISSdytso2018}.

\begin{lemma}[KKT conditions]\label{lem:KKT}
The capacity-achieving distribution $P_{X^\star}$ and the 
induced output distribution $P_{Y^\star}$ satisfy the following
for every $A>0$:
\begin{align}
    \sfD(P_{Y|X}(\cdot|x)\|P_{Y^\star})
    &\le C(A), \quad x\in[-A,A],
    \label{eq:KKT_upper_bound}\\
    \sfD(P_{Y|X}(\cdot|x)\|P_{Y^\star})
    &= C(A), \quad x\in\supp(P_{X^\star}).
    \label{eq:equality_eq_in_KKT}
\end{align}
Moreover, letting
\begin{align}
    c^\star&=\rme^{-C(A)-h(Z)}=  \rme^{- h(Y^\star)},\\
    g(y)&=\log\frac{f_{Y^\star}(y)}{c^\star},
    \label{eq:def_g}
\end{align}
the conditions in \eqref{eq:KKT_upper_bound} and
\eqref{eq:equality_eq_in_KKT} can be equivalently expressed as
\begin{align}
    \bbE[g(x+Z)]&\ge 0, \quad x\in[-A,A],
    \label{eq:KKT_g_inequality}\\
    \bbE[g(x+Z)]&=0, \quad x\in\supp(P_{X^\star}).
    \label{eq:KKT_g_equality}
\end{align}
\end{lemma}

\subsection{Properties of the Output Distribution}
\label{sec:Output_PDF}

We now produce a few new properties of the optimal
distributions.

\begin{lemma}\label{lem:properties_optimal_output}
Let $P_{X^\star}$ be the capacity-achieving input distribution
and let $f_{Y^\star}$ be the induced output pdf.
Let $c^\star$ and $g$ be as defined in Lemma~\ref{lem:KKT}.
Then, the following properties hold for every $A>0$:
\begin{itemize}
    \item For every $y\in\bbR$,
    \begin{equation}
        f_{Y^\star}(y)\le \rme\, c^\star.
        \label{eq:optimal_density_upper}
    \end{equation}

    \item For every $y\in[-A,A]$,
    \begin{equation}
        f_{Y^\star}(y)\ge\rme^{-b_0}c^\star,
        \label{eq:optimal_density_lower}
    \end{equation}
    where
    \begin{equation}
        b_0=\frac{2}{\sqrt{\pi}}+\frac{1}{\pi}<2.
        \label{eq:def_b0}
    \end{equation}

    \item For every $t\ge0$,
    \begin{equation}
        c^\star\rme^{-2-\frac{t^2}{2}- \sqrt{6}t}
        \le f_{Y^\star}(\pm(A+t))
        \le c^\star\rme^{1-\frac{t^2}{2}}.
        \label{eq:optimal_density_tails}
    \end{equation}
\end{itemize}
Consequently, we have that
\begin{align}
    g(y)&\le1,\qquad y\in\bbR,
    \label{eq:g_upper}\\
    g(y)&\ge-b_0,\qquad y\in[-A,A],
    \label{eq:g_lower}\\
    |g(\pm(A+t))|
    &\le2+\frac{t^2}{2}+\sqrt{6}t,
    \qquad t\ge0.
    \label{eq:g_tail}
\end{align}
\end{lemma}

\begin{proof}
The bound in \eqref{eq:optimal_density_upper} and the upper
bound in \eqref{eq:optimal_density_tails} follow from
properties (P2) and (P3), respectively, of
\cite[Prop.~1]{improvedBoundsGaussianAmplitude}.

To establish the remaining bounds, recall that, by the
Hatsell-Nolte identity \cite{dytso2022conditional}, 
\begin{align}
    g''(y)
    &=\frac{\rmd^2}{\rmd y^2}\log f_{Y^\star}(y)\\
    &=\Var(X^\star|Y^\star=y)-1\\
    &\ge-1.
\end{align}
Thus, the function $y\mapsto g(y)+y^2/2$ is convex,
and, for every $y,t\in\bbR$,
\begin{equation}
    g(y+t)\ge g(y)+tg'(y)-\frac{t^2}{2}.
    \label{eq:g_semiconvexity}
\end{equation}
Setting $t=g'(y)$ and using the fact that $g(y)\le1$,
we arrive at
\begin{equation}
    1\ge g(y)+\frac{(g'(y))^2}{2}.
\end{equation}
Consequently,
\begin{equation}
    |g'(y)|\le\sqrt{2(1-g(y))}.
    \label{eq:g_derivative_bound}
\end{equation}

We next show that the function
\begin{equation}
    v(y)=\sqrt{1-g(y)}
\end{equation}
is $1/\sqrt{2}$-Lipschitz. Indeed, for every
$\varepsilon>0$, using \eqref{eq:g_derivative_bound},
we have that
\begin{align}
    \left|\frac{\rmd}{\rmd y}
    \sqrt{1-g(y)+\varepsilon}\right|
    &=\frac{|g'(y)|}{2\sqrt{1-g(y)+\varepsilon}}\\
    &\le\frac{1}{\sqrt{2}}.
\end{align}
Letting $\varepsilon\downarrow0$, we arrive at
\begin{equation}
    |v(y)-v(x)|\le\frac{|y-x|}{\sqrt{2}},
    \qquad x,y\in\bbR.
    \label{eq:v_lipschitz}
\end{equation}

Consequently, for every $x\in[-A,A]$,
\begin{align}
    v(x)
    &\le\bbE[v(x+Z)]
    +\frac{1}{\sqrt{2}}\bbE[|Z|]\\
    &\le\sqrt{1-\bbE[g(x+Z)]}
    +\frac{1}{\sqrt{\pi}}\\
    &\le1+\frac{1}{\sqrt{\pi}},
\end{align}
where the first inequality follows from
\eqref{eq:v_lipschitz}; the second inequality follows
from Jensen's inequality; and the last inequality
follows from the KKT condition in
\eqref{eq:KKT_g_inequality}.
Therefore,
\begin{equation}
    g(x) = 1-v(x)^2\ge-\frac{2}{\sqrt{\pi}}-\frac{1}{\pi}>-2,
    \qquad x\in[-A,A],
    \label{eq:g_interior_lower_strong}
\end{equation}
which establishes \eqref{eq:g_lower}, hence \eqref{eq:optimal_density_lower}.

Finally, using \eqref{eq:v_lipschitz} once again,
for every $t\ge0$, we have that
\begin{align}
    v(\pm(A+t))
    &\le v(\pm A)+\frac{t}{\sqrt{2}}\\
    &\le\sqrt{3}+\frac{t}{\sqrt{2}}.
\end{align}
Consequently,
\begin{align}
    g(\pm(A+t))
    &=1-v^2(\pm(A+t))\\
    &\ge-2-\sqrt{6}t-\frac{t^2}{2},
\end{align}
which establishes the lower bound in \eqref{eq:g_tail}, and hence in
\eqref{eq:optimal_density_tails}.  This concludes the proof.

\end{proof}

One key result of this work will be to show that the output distribution is exponentially close to a constant $c^\star$ on $[-A,A]$. To do this, we will need to connect the KKT conditions with the difference $f_{Y^\star}-c^\star$. The next lemma will allow us to establish such a connection. 

\begin{lemma}\label{lem:comparison_inequalities}
Let $c^\star$ and $g$ be as defined in Lemma~\ref{lem:KKT}.
Then, for every $y\in[-A,A]$,
\begin{align}
    (f_{Y^\star}(y)-c^\star)g(y)
    &\ge c_1c^\star g^2(y),
    \label{eq:comparison_g}\\
    (f_{Y^\star}(y)-c^\star)^2
    &\le c_2c^\star(f_{Y^\star}(y)-c^\star)g(y),
    \label{eq:comparison_density}
\end{align}
where
\begin{equation}
    c_1=\frac{1-\rme^{-b_0}}{b_0},
    \qquad c_2=\rme-1,
\end{equation}
and $b_0$ is as defined in \eqref{eq:def_b0}.
\end{lemma}

\begin{proof}
Define the increasing function
\begin{equation}
    \rho(t)=\int_0^1\rme^{st}\rmd s
    =\frac{\rme^t-1}{t},
\end{equation}
where the value at $t=0$ is defined by continuity.
By  \eqref{eq:g_upper} and
 \eqref{eq:g_lower}, we have that
$-b_0\le g(y)\le1$ for every $y\in[-A,A]$.
Consequently,
\begin{equation}
    c_1=\rho(-b_0)\le\rho(g(y))\le\rho(1)=c_2.
    \label{eq:exp_ratio_bounds}
\end{equation}

Using the definition of $g$, we have that
\begin{equation}
    f_{Y^\star}(y)-c^\star
    =c^\star g(y)\rho(g(y)).
\end{equation}
Therefore, 
\begin{align}
    (f_{Y^\star}(y)-c^\star)g(y)=c^\star g^2(y)\rho(g(y))\ge c_1c^\star g^2(y),
\end{align}
and
\begin{align}
    (f_{Y^\star}(y)-c^\star)^2
    &=c^\star(f_{Y^\star}(y)-c^\star)
    g(y)\rho(g(y))\le c_2c^\star(f_{Y^\star}(y)-c^\star)g(y),
\end{align}
where both inequalities follow from
\eqref{eq:exp_ratio_bounds} and the fact that
$(f_{Y^\star}(y)-c^\star)g(y)\ge0$.
\end{proof}

\subsection{Capacity Upper and Lower Bounds}
\label{sec:capacity_bounds}
We next recall some well-known bounds on the capacity
of the amplitude-constrained AWGN channel and derive
the corresponding bounds on $c^\star$.

\begin{lemma}[Capacity bounds]\label{lem:capacity_bounds}
For every $A>0$, the capacity of the amplitude-constrained
AWGN channel satisfies
\begin{equation}
    \frac{1}{2}\log\left(1+\frac{2A^2}{\pi\rme}\right)
    \le C(A)
    \le \log\left(1+\frac{2A}{\sqrt{2\pi\rme}}\right).
    \label{eq:capacity_bounds}
\end{equation}
Consequently, $c^\star$, as defined in
Lemma~\ref{lem:KKT}, satisfies
\begin{equation}
    \frac{1}{2A+\sqrt{2\pi\rme}}
    \le c^\star
    \le \frac{1}{\sqrt{4A^2+2\pi\rme}}.
    \label{eq:reference_density_bounds}
\end{equation}
In particular, as $A\to\infty$, we have that
\begin{equation}
    c^\star=\frac{1}{2A}+O(A^{-2}).
    \label{eq:reference_density_scaling}
\end{equation}
\end{lemma}

\begin{proof}
The lower bound in \eqref{eq:capacity_bounds} is due
to Shannon \cite[Sec.~25]{Shannon:1948},
and the upper bound is due to McKellips
\cite{mckellips2004simple}; see also
\cite[Sec.~IV.A]{thangaraj2017capacity}.

The bounds in \eqref{eq:reference_density_bounds}
follow by substituting \eqref{eq:capacity_bounds}
into the definition of $c^\star$ and using the fact
that $h(Z)=\frac{1}{2}\log(2\pi\rme)$.
These bounds were also reported in
\cite[Prop.~1, Property~(P2)]{improvedBoundsGaussianAmplitude}.

Finally, \eqref{eq:reference_density_scaling}
follows directly from
\eqref{eq:reference_density_bounds}.
\end{proof}

\subsection{Weighted Gaussian Convolution}
\label{sec:weighted_gaussian_convolution}

For a finite signed measure $\mu$ supported on $[-A,A]$
and a bounded measurable function $\chi$, define
\begin{align}
    R_\chi(y)
    &=\int_{-A}^A(\chi(x)-\chi(y))
    \phi(y-x)\rmd\mu(x)\\
    &=(\phi*(\chi\mu))(y)-\chi(y)(\phi*\mu)(y),
\end{align}
where $\chi\mu$ denotes the signed measure defined by
$\rmd(\chi\mu)(x)=\chi(x)\rmd\mu(x)$.
We refer to $R_\chi$ as the commutator since it
quantifies the extent to which Gaussian convolution
and multiplication by $\chi$ fail to commute.
The following lemma establishes a bound on $R_\chi$
for a family of exponential weight functions. As will become
apparent later, this result is central to the
emergence of the scaling exponent $4/3$.

\begin{lemma}[Gaussian commutator bound]
\label{lem:Gaussian_commutator}
Let $\mu$ be a finite signed measure supported on
$[-A,A]$, and let $\Lambda=\Lambda(A)>0$ satisfy
\begin{equation}
    \log A=o(\Lambda),\qquad \Lambda=o(A).
\end{equation}
Define the weight function
\begin{equation}
    \chi_\Lambda(y)=
    \exp\left(\Lambda
    \left(1-\frac{y^2}{A^2}\right)\right),
    \qquad y\in\bbR,
\end{equation}
and let
\begin{align}
    R_{\chi_\Lambda}(y)
    &=\int_{-A}^A
    (\chi_\Lambda(x)-\chi_\Lambda(y))
    \phi(y-x)\rmd\mu(x).
\end{align}
Then,
\begin{align}
    \left\|\chi_\Lambda^{-1/2}
    R_{\chi_\Lambda}\right\|_{2,[-A,A]}
    &\le (2+o(1))\frac{\Lambda^{3/2}}{A}\left(
    \left\|\chi_\Lambda^{1/2}(\phi*\mu)\right\|_2
    +\frac{\|\mu\|_{\rm TV}}{A}
    \right),
    \label{eq:Gaussian_commutator_bound}
\end{align}
where the $o(1)$ term is independent of $\mu$.
\end{lemma}

\begin{proof}
See Appendix~\ref{app:Gaussian_commutator}.
\end{proof}

The key quantity in
\eqref{eq:Gaussian_commutator_bound}
is $\Lambda^{3/2}/A$.
In particular, this quantity remains bounded
when $\Lambda$ is of order $A^{2/3}$.
As we will show in Section~\ref{sec:main_results},
this observation ultimately leads to the lower
bound on the support cardinality of order
$A^{4/3}$. Commutation relations between Gaussian convolution
and multiplication by polynomial weights have been
studied in \cite{kusaba2023weighted,huang2025remarks}.
Here, we establish a commutator bound for a family
of exponential weights in terms of the weighted
$L^2$ norm of the Gaussian convolution itself.

\subsection{Gaussian Deconvolution and Probability Mass Bounds}
\label{sec:Gaussian_deconvolution}

In this section, we establish a connection between
how well the output pdf of a Gaussian channel
approximates a constant in a neighborhood of a
point $t$ and the probability mass of the input
distribution at $t$. In particular, the following
lemma shows that the flatter the output pdf is in
a neighborhood of $t$, the smaller the probability
mass $P_X(\{t\})$ must be.

\begin{lemma}[Gaussian deconvolution bound]
\label{lem:Gaussian_deconvolution}
Let $Y=X+Z$, where $X$ and $Z$ are independent
and $Z\sim\cN(0,1)$. Suppose that, for some
$a_0>0$ and $M>0$,
\begin{equation}
    f_Y(y)\le Ma_0,\qquad y\in\bbR.
    \label{eq:deconvolution_density_bound}
\end{equation}
Fix $\sigma>1$ and let
\begin{equation}
    s=\sqrt{\sigma^2-1},
    \qquad
    \kappa=\frac{\sigma^2}{\sigma^2-1}.
\end{equation}
Then, for every $t\in\bbR$, $T>0$, and $r>0$,
\begin{align}
    P_X(\{t\})
    &\le \frac{2\pi a_0}{T}
    +\epsilon_1+\epsilon_2,
    \label{eq:Gaussian_deconvolution_bound}
\end{align}
where
\begin{align}
    \epsilon_1
    &=\frac{\pi^{1/4}\sigma}{\sqrt{s}}
    \rme^{\frac{\kappa T^2}{2}}
    \|f_Y-a_0\|_{2,[t-r,t+r]},\\
    \epsilon_2
    &=2\sqrt{2\pi}\sigma(1+M)a_0
    \rme^{\frac{\kappa T^2}{2}}
    Q\left(\frac{r}{s}\right).
\end{align}
\end{lemma}

\begin{proof}
For $T>0$, define the function
\begin{equation}
    w_T(x)=
    \rme^{-\frac{x^2}{2\sigma^2}}
    \left(\frac{\sin(Tx/2)}{Tx/2}\right)^2,
    \label{eq:deconvolution_test_function}
\end{equation}
where the value at $x=0$ is defined by continuity.
Note that $w_T$ satisfies
\begin{align}
    w_T(x)&\ge0,\qquad x\in\bbR,\\
    w_T(0)&=1,\\
    \int_{\bbR}w_T(x)\rmd x
    &\le\frac{2\pi}{T}.
    \label{eq:deconvolution_test_integral}
\end{align}
The last inequality follows from
\begin{equation}
    \int_{\bbR}
    \left(\frac{\sin(Tx/2)}{Tx/2}\right)^2
    \rmd x=\frac{2\pi}{T}.
\end{equation}
Consequently, we have that
\begin{equation}
    P_X(\{t\}) = P_X(\{t\}) w_T(0) \le\bbE[w_T(X-t)].
    \label{eq:atom_mass_test_function}
\end{equation}

Our objective is to express the right-hand side of
\eqref{eq:atom_mass_test_function} in terms of
the output pdf $f_Y$. To this end, note that
\begin{equation}
    w_T(x)=
    \frac{\phi_\sigma(x)}{\phi_\sigma(0)}
    \int_{-T}^T
    a_T(\omega)\rme^{\rmi\omega x}\rmd\omega,
    \label{eq:deconvolution_Fourier_representation}
\end{equation}
where
\begin{equation}
    a_T(\omega)=
    \frac{1}{T}\left(1-\frac{|\omega|}{T}\right),
    \qquad \omega\in[-T,T].
\end{equation}
In particular, $a_T$ is nonnegative and
\begin{equation}
    \int_{-T}^T a_T(\omega)\rmd\omega=1.
\end{equation}

Define the function
\begin{equation}
    G_T(y)=
    \frac{\phi_s(y)}{\phi_\sigma(0)}
    \int_{-T}^T
    a_T(\omega)
    \rme^{\frac{\kappa\omega^2}{2}}
    \rme^{\rmi\kappa\omega y}\rmd\omega.
    \label{eq:inverse_Gaussian_test_function}
\end{equation}
We next show that
\begin{equation}
    (\phi*G_T)(x)=w_T(x).
    \label{eq:Gaussian_deconvolution_identity}
\end{equation}
By completing the square, we have that
\begin{equation}
    \phi(x-y)\phi_s(y)
    =
    \phi_\sigma(x)
    \phi_{s/\sigma}
    \left(y-\frac{x}{\kappa}\right).
\end{equation}
Consequently, using the characteristic function
of a Gaussian random variable, we arrive at
\begin{align}
    &\int_{\bbR}
    \phi(x-y)\phi_s(y)
    \rme^{\rmi\kappa\omega y}\rmd y=
    \phi_\sigma(x)
    \rme^{\rmi\omega x}
    \rme^{-\frac{\kappa\omega^2}{2}}. \label{eq:char_func_Gaussian}
\end{align}
Hence, we have
\begin{align}
    (\phi*G_T)(x) &= \int_{\bbR} \phi(x-y) G_T(y) \rmd y \\
    &= \int_{\bbR} \phi(x-y) \frac{\phi_s(y)}{\phi_\sigma(0)}
    \int_{-T}^T
    a_T(\omega)
    \rme^{\frac{\kappa\omega^2}{2}}
    \rme^{\rmi\kappa\omega y}\rmd\omega \rmd y  \\
    &= \int_{-T}^T
    a_T(\omega)
    \rme^{\frac{\kappa\omega^2}{2}}
    \int_{\bbR} \phi(x-y) \frac{\phi_s(y)}{ \phi_\sigma(0)} \rme^{\rmi\kappa\omega y}\rmd y \rmd \omega \label{eq:apply_Fubini} \\
    &= \int_{-T}^T
    a_T(\omega)
    \rme^{\frac{\kappa\omega^2}{2}} \frac{\phi_\sigma(x)}{\phi_\sigma(0)}
    \rme^{\rmi\omega x}
    \rme^{-\frac{\kappa\omega^2}{2}} \rmd \omega \label{eq:apply_charfun_Gaussian}  \\
    &= w_T(x),
\end{align}
where \eqref{eq:apply_Fubini} follows from applying Fubini's theorem, and \eqref{eq:apply_charfun_Gaussian} follows from \eqref{eq:char_func_Gaussian}.

Moreover, by \eqref{eq:inverse_Gaussian_test_function},
we have that 
\begin{align}
    |G_T(y)| &\le
    \frac{\phi_s(y)}{\phi_\sigma(0)}\int_{-T}^Ta_T(\omega)\rme^{\frac{\kappa\omega^2}{2}}\rmd\omega\\
    &\le\frac{\phi_s(y)}{\phi_\sigma(0)}\rme^{\frac{\kappa T^2}{2}}
    \int_{-T}^T a_T(\omega)\rmd\omega\\
    &=\frac{\phi_s(y)}{\phi_\sigma(0)}\rme^{\frac{\kappa T^2}{2}}\\
    &=\frac{\sigma}{s}\rme^{\frac{\kappa T^2}{2}}\rme^{-\frac{y^2}{2s^2}},
    \label{eq:deconvolution_pointwise_bound}
\end{align}
where the first inequality follows from the triangle
inequality and the nonnegativity of $a_T$; the second
inequality follows from the fact that $\omega^2\le T^2$
for every $\omega\in[-T,T]$; and the first equality
follows from the fact that $a_T$ integrates to one.

Consequently,
\begin{align}
    \|G_T\|_2
    &\le
    \frac{\pi^{1/4}\sigma}{\sqrt{s}}
    \rme^{\frac{\kappa T^2}{2}},
    \label{eq:deconvolution_L2_bound}\\
    \int_{|y|>r}|G_T(y)|\rmd y
    &\le
    2\sqrt{2\pi}\sigma
    \rme^{\frac{\kappa T^2}{2}}
    Q\left(\frac{r}{s}\right).
    \label{eq:deconvolution_tail_bound}
\end{align}

Using \eqref{eq:Gaussian_deconvolution_identity},
we obtain
\begin{align}
    \bbE[w_T(X-t)]
    &=\bbE[G_T(Y-t)]\\
    &=\int_{\bbR}G_T(y-t)f_Y(y)\rmd y\\
    &=a_0\int_{\bbR}G_T(y)\rmd y
+
    \int_{\bbR}G_T(y-t)(f_Y(y)-a_0)\rmd y.
    \label{eq:deconvolution_decomposition}
\end{align}
Note that, by \eqref{eq:Gaussian_deconvolution_identity}
and \eqref{eq:deconvolution_test_integral}, \begin{align}
    \int_{\bbR}G_T(y)\rmd y
    &=\int_{\bbR}\int_{\bbR}
    \phi(x-y)G_T(y)\rmd y\rmd x\\
    &=\int_{\bbR}w_T(x)\rmd x\\
    &\le\frac{2\pi}{T},
\end{align}
where the first equality follows from Fubini's theorem
and the fact that $\phi$ integrates to one; the second
equality follows from \eqref{eq:Gaussian_deconvolution_identity};
and the inequality follows from
\eqref{eq:deconvolution_test_integral}.
Therefore, splitting the last integral in
\eqref{eq:deconvolution_decomposition} over
$[t-r,t+r]$ and its complement, we arrive at
\begin{align}
    P_X(\{t\})
    &\le\frac{2\pi a_0}{T}
    +\|G_T\|_2\|f_Y-a_0\|_{2,[t-r,t+r]}
+(1+M)a_0
    \int_{|y|>r}|G_T(y)|\rmd y,
\end{align}
where we have used
\eqref{eq:atom_mass_test_function},
the Cauchy--Schwarz inequality, and
\eqref{eq:deconvolution_density_bound}.

Finally, substituting
\eqref{eq:deconvolution_L2_bound}
and \eqref{eq:deconvolution_tail_bound}
into the above inequality establishes
\eqref{eq:Gaussian_deconvolution_bound}.
\end{proof}

The key quantity in
\eqref{eq:Gaussian_deconvolution_bound}
is the frequency parameter $T$.
Increasing $T$ decreases the first term on the
right-hand side of
\eqref{eq:Gaussian_deconvolution_bound},
while increasing the two error terms
$\epsilon_1$ and $\epsilon_2$.
Thus, the flatter the output pdf is in a
neighborhood of $t$, the larger the value of
$T$ that can be selected and, consequently,
the smaller the resulting upper bound on
$P_X(\{t\})$.
As we will see later, the exponential flatness
of the optimal output pdf allows us to select
$T$ of order $A^{1/3}$, thereby establishing
another lower bound on the support cardinality
of order $A^{4/3}$.

\begin{rem}
The proof of Lemma~\ref{lem:Gaussian_deconvolution}
is inspired by the deconvolution techniques in
\cite{calmon2018strong}, which also employ a
sinc-squared test function.
While the bounds in \cite{calmon2018strong}
are in terms of global distances between the
convolved distributions, here we are interested
in exploiting the local flatness of the output pdf.
To this end, the additional Gaussian factor in our
test function allows us to localize the deconvolution
argument and obtain explicit upper bounds on the
individual probability masses of the input distribution.
\end{rem}

\section{Main Results}
\label{sec:main_results}
In this section, we present the main results of this work. 

\subsection{On the Exponential Flatness of the Optimal Output Distribution}
\label{sec:exponential_flatness}

From Lemma~\ref{lem:properties_optimal_output}, we know that the optimal output pdf $f_{Y^\star}$ is bounded from above and below by constant multiples of $c^\star$ on $[-A,A]$. In this section, we strengthen these bounds and quantify how well $f_{Y^\star}$ approximates $c^\star$. In particular, we show that the optimal output pdf is exponentially close to $c^\star$ in the interior of $[-A,A]$.

For a nonnegative bounded function $\chi$ on $[-A,A]$,
define the weighted approximation error
\begin{equation}
    \cE(\chi)
    =\int_{-A}^A
    \chi(y)(f_{Y^\star}(y)-c^\star)g(y)\rmd y,
    \label{eq:weighted_approximation_error}
\end{equation}
where the function $g$ is defined in Lemma \ref{lem:KKT}.

We now present the key results which show where the particular scaling exponent $4/3$ comes from.  

\begin{lemma}\label{lem:exponential_weight}
Let $\Lambda=\Lambda(A)>0$ be such that
\begin{equation}
    \log A=o(\Lambda),\qquad \Lambda=o(A),
\end{equation}
and let
\begin{equation}
    \chi_\Lambda(y)=
    \exp\left(\Lambda
    \left(1-\frac{y^2}{A^2}\right)\right).
    \label{eq:weight_family}
\end{equation}
Then, 
\begin{align}
    \cE(\chi_\Lambda)
    &\le (B_1+B_2)c^\star+ \left(2\sqrt{\frac{c_2}{c_1}}+o(1)\right)
    \frac{\Lambda^{3/2}}{A}\cE(\chi_\Lambda)
    +O\left(
    \frac{\Lambda^{3/2}}{A}
    \sqrt{c^\star\cE(\chi_\Lambda)}
    \right),
    \label{eq:weighted_J3_bound}
\end{align}
where $c_1$ and $c_2$ are as defined in
Lemma~\ref{lem:comparison_inequalities} and 
\begin{align}
     B_1&=8\left(\sqrt{\rme}
    (1-Q(1))-\frac{1}{2}\right),\\
    B_2&=2\sqrt{\rme}(1+\rme)(3+\sqrt{6}).
\end{align}
\end{lemma}
\begin{proof}
See Section~\ref{sec:optimal_output_approximation}.
\end{proof}

The key quantity in Lemma~\ref{lem:exponential_weight}
is $\Lambda^{3/2}/A$. Our objective is to choose
$\Lambda$ as large as possible while ensuring that
the coefficient of $\cE(\chi_\Lambda)$ on the
right-hand side of \eqref{eq:weighted_J3_bound}
remains strictly less than one.

\begin{theorem}
    \label{thm:exponential_approximation}
Fix
\begin{equation}
    0<\alpha<
    \left(\frac{4c_2}{c_1}\right)^{-1/3},
\end{equation}
where $c_1$ and $c_2$ are as defined in
Lemma~\ref{lem:comparison_inequalities}.
Then, there exist constants $A_0>0$ and $K_\alpha>0$
such that, for every $A\ge A_0$,
\begin{equation}
    \int_{-A}^A \exp\left(\alpha A^{2/3}
    \left(1-\frac{y^2}{A^2}\right)\right)
    \left(f_{Y^\star}(y)-c^\star\right)^2 \rmd y\le K_\alpha(c^\star)^2.
    \label{eq:exponential_approximation}
\end{equation}
\end{theorem}

\begin{proof}
For notational convenience, let
\begin{equation}
    \chi_A(y)=\exp\left(\alpha A^{2/3}
    \left(1-\frac{y^2}{A^2}\right)\right).
\end{equation}
Applying Lemma~\ref{lem:exponential_weight} with
$\Lambda=\alpha A^{2/3}$, we arrive at
\begin{align}
    \cE(\chi_A)
    &\le\left(2\alpha^{3/2}\sqrt{\frac{c_2}{c_1}}
    +o(1)\right)\cE(\chi_A)+O\left(\sqrt{c^\star\cE(\chi_A)}\right)
    +O(c^\star).
\end{align}
Since, by assumption,
\begin{equation}
    2\alpha^{3/2}\sqrt{\frac{c_2}{c_1}}<1,
\end{equation}
an application of Young's inequality  gives 
\begin{align}
    \cE(\chi_A)
    &\le\left(2\alpha^{3/2}\sqrt{\frac{c_2}{c_1}}
    +o(1)\right)\cE(\chi_A)
    +O\left(\sqrt{c^\star\cE(\chi_A)}\right)
    +O(c^\star)\\
    &\le\left(2\alpha^{3/2}\sqrt{\frac{c_2}{c_1}}
    +\varepsilon+o(1)\right)\cE(\chi_A)
    +O(c^\star)\\
    &\le\theta_\alpha\cE(\chi_A)+K_\alpha'c^\star,
    \label{eq:weighted_error_absorption}
\end{align}
where the second inequality follows from Young's
inequality (i.e., $ab\le\varepsilon a^2+
\frac{b^2}{4\varepsilon}$ for every $a,b\ge0$ and
$\varepsilon>0$), and the last inequality follows by
choosing $\varepsilon>0$ sufficiently small such that
\begin{equation}
    2\alpha^{3/2}\sqrt{\frac{c_2}{c_1}}
    +\varepsilon<1.
\end{equation}
Here, $\theta_\alpha\in(0,1)$ and $K_\alpha'>0$
are constants independent of $A$, and the last
inequality holds for all sufficiently large $A$.
Consequently,
\begin{equation}
    \cE(\chi_A)
    \le\frac{K_\alpha'}{1-\theta_\alpha}c^\star.
\end{equation}
Finally, by \eqref{eq:comparison_density}, we have that
\begin{align}
    &\int_{-A}^A\chi_A(y)
    (f_{Y^\star}(y)-c^\star)^2\rmd y
\le c_2c^\star\cE(\chi_A) \le\frac{c_2K_\alpha'}{1-\theta_\alpha}
    (c^\star)^2.
\end{align}
Setting $K_\alpha=c_2K_\alpha'/(1-\theta_\alpha)$
concludes the proof.
\end{proof}

\begin{rem}
In \cite[Thm.~4.16]{zhang1994discrete}, Zhang showed that
\begin{equation}
    \lim_{\substack{A\to\infty\\ A-B\to\infty}}
    \sup_{|y|\le B}|2Af_{Y^\star}(y)-1|=0,
\end{equation}
where $0<B<A$.
The result in Theorem~\ref{thm:exponential_approximation}
can be viewed as a quantitative counterpart of this
asymptotic flatness result.
While Zhang's result establishes uniform convergence
in the interior of $[-A,A]$, our result quantifies
the approximation error in a weighted quadratic sense
and shows that, on any fixed fractional interior
of $[-A,A]$, the approximation error with respect to
$c^\star$ decays exponentially in $A^{2/3}$.
On the other hand, Zhang's result guarantees convergence
in a larger regime approaching the boundaries of $[-A,A]$.
\end{rem}

\begin{figure}[t]
    \centering
    \input{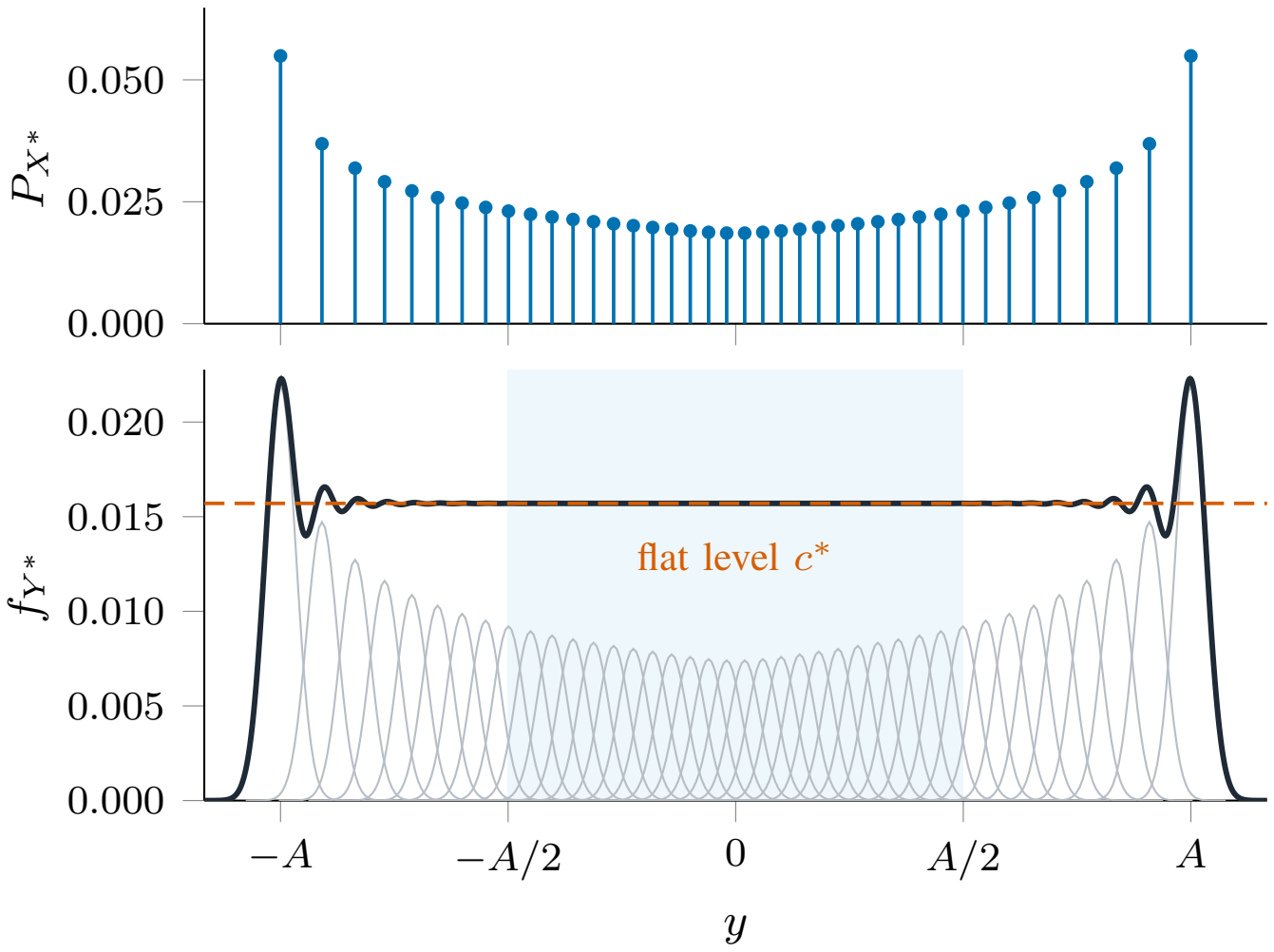}
    \caption{The capacity-achieving input distribution
    (top) and the corresponding optimal output pdf
    (bottom) for $A=29.85$ and
    $|\supp(P_{X^\star})|=40$.
    The individual Gaussian mixture components are
    shown in gray, and the reference level $c^\star$
    is indicated by the dashed horizontal line.
    Observe the flatness of the optimal output pdf
    in the interior of $[-A,A]$ and the more pronounced
    deviations near the boundaries.}
    \label{fig:output_pdf}
\end{figure}

\begin{figure}[t]
    \centering
    \input{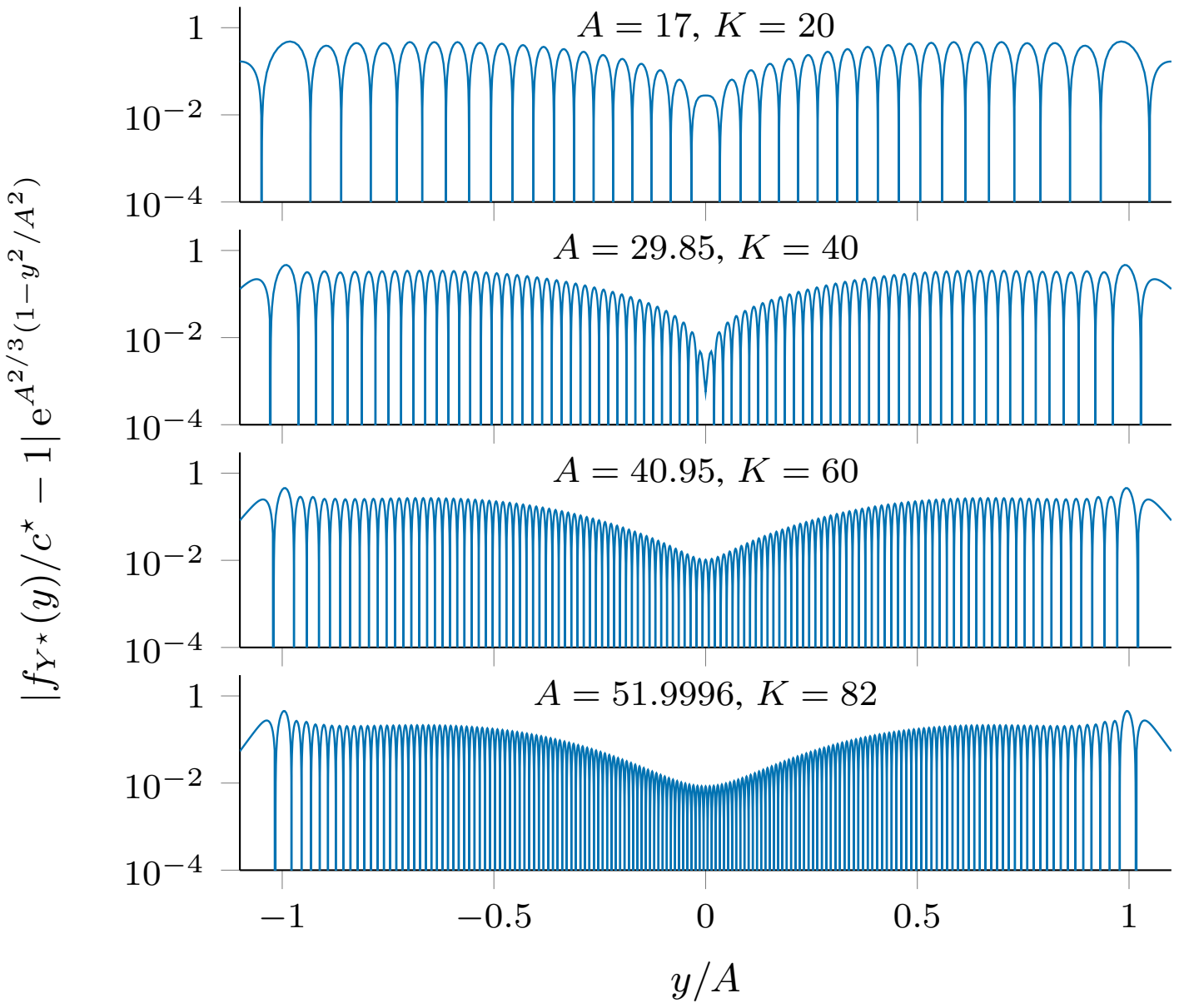}
    \caption{Pointwise behavior of the exponentially weighted error for four different values of $A$. The number of optimal input masses $K$ is also reported.}
    \label{fig:flatness_weighted}
\end{figure}

Note that the weight function
\begin{equation}
    \chi_A(y)=\exp\left(\alpha A^{2/3}
    \left(1-\frac{y^2}{A^2}\right)\right)
\end{equation}
assigns exponentially larger weights to the approximation
error in the interior of $[-A,A]$ than near its boundaries.
In particular, the weight function attains its maximum
value of $\rme^{\alpha A^{2/3}}$ at the origin and
decreases to one at the endpoints $\pm A$.
The motivation for such a weight function can be seen
from Fig.~\ref{fig:output_pdf}, where we plot the optimal
input distribution and the corresponding optimal output pdf, and from Fig.~\ref{fig:flatness_weighted}, where we plot the exponentially weighted error $|f_{Y^\star}(y)/c^\star-1| \chi_A(y)$ for $\alpha=1$.
Observe that the optimal output pdf is  flat
and very close to the constant $c^\star$
in the bulk of the interval $[-A,A]$, while exhibiting
more pronounced deviations from $c^\star$ near the
boundaries. Moreover, Fig.~\ref{fig:flatness_weighted} shows that the weighted error is bounded by small constants throughout the interval $y \in [-A,A]$. The weight function in
Theorem~\ref{thm:exponential_approximation} captures
precisely this spatial dependence of the approximation
error. 

Before concluding this section, we present the following consequence of the exponential flatness of the optimal output distribution.

\begin{lemma}
\label{lem:asymptotic_uniformity}
As $A\to\infty$, we have that
\begin{equation}
    \frac{X^\star}{A}\xrightarrow{d}U,
    \label{eq:asymptotic_uniformity}
\end{equation}
where $U$ is uniformly distributed on $[-1,1]$
and $\xrightarrow{d}$ denotes convergence in
distribution.
\end{lemma}

\begin{proof}
By Theorem~\ref{thm:exponential_approximation}
and the Cauchy--Schwarz inequality, we have that
\begin{align}
    \int_{-A}^A
    |f_{Y^\star}(y)-c^\star|\rmd y
    &\le \sqrt{2AK_\alpha}c^\star =O(A^{-1/2}),
\end{align}
where the last equality follows from
\eqref{eq:reference_density_scaling}.

Consequently,
\begin{align}
    \int_{-1}^1
    \left|Af_{Y^\star}(Au)-\frac{1}{2}\right|
    \rmd u &\le
    \int_{-A}^A|f_{Y^\star}(y)-c^\star|\rmd y
    +|2Ac^\star-1|\\
    &=O(A^{-1/2}),
\end{align}
where the last equality follows from
\eqref{eq:reference_density_scaling}.
Since $Af_{Y^\star}(Au)$ is a pdf, the above
bound also implies that
\begin{equation}
    \bbP(|Y^\star|>A)=O(A^{-1/2}).
\end{equation}
Therefore,
\begin{equation}
    \frac{Y^\star}{A}\xrightarrow{d}U.
\end{equation}

Finally, using the fact that
\begin{equation}
    \frac{X^\star}{A}
    =\frac{Y^\star}{A}-\frac{Z}{A},
\end{equation}
and that $Z/A$ converges to zero in probability,
an application of Slutsky's theorem concludes
the proof.
\end{proof}

\subsection{Local Lower Bounds on the Cardinality}
\label{sec:local_cardinality}
One key new technique in this paper is the ability to use the exponential flatness of $f_{Y^\star}$ to bound the number of support points in a given interval. 

More specifically, fix some $\delta\in(0,1)$ and let $L=A^{2/3}$.
Partition the interval 
$[-A\sqrt{1-\delta},A\sqrt{1-\delta}]$
into $N$ disjoint intervals of length $2L$ and
a possibly remaining interval of length less than $2L$,
where
\begin{equation}
    N=\left\lfloor\frac{A\sqrt{1-\delta}}{L}\right\rfloor   = \left\lfloor A^{1/3 }\sqrt{1-\delta}\right\rfloor 
\end{equation}
In particular, let
\begin{equation}
    W_i=[x_i,x_i+2L),
    \quad i=1,\ldots,N,
\end{equation}
where
\begin{equation}
    x_i=-A\sqrt{1-\delta}+2L(i-1).
\end{equation}
Since the intervals are pairwise disjoint, we have
\begin{equation}
    |\supp(P_{X^\star})|
    \ge \sum_{i=1}^N |\supp(P_{X^\star})\cap W_i|,
    \label{eq:global_to_local_count}
\end{equation}
where we have discarded the remaining interval of length less than $2L$.

One of the key contributions of this work is to characterize a set of techniques that can be used to prove lower bounds on the number of support points in the individual intervals $W_i$, as shown next.

\begin{theorem}\label{thm:local_cardinality_bound}
Fix $\delta\in(0,1)$ and let $W_i$, $i=1,\ldots,N$,
be as defined above. Moreover, let
\begin{equation}
    u_i=\inf_{y\in W_i}
    \left(1-\frac{y^2}{A^2}\right).
    \label{eq:local_weight_exponent}
\end{equation}
Define the constants
\begin{equation}
    c_1=\frac{1-\rme^{-b_0}}{b_0},
    \qquad
    c_2=\rme-1,
    \qquad
    b_0=\frac{2}{\sqrt{\pi}}+\frac{1}{\pi}.
\end{equation}
Then, for every
\begin{equation}
    0<\beta<
    \left(\frac{4c_2}{c_1}\right)^{-1/3},
\end{equation}
there exists a constant $A_0>0$, depending only on
$\beta$ and $\delta$, such that, for every $A\ge A_0$
and every $i=1,\ldots,N$,
\begin{equation}
    |\supp(P_{X^\star})\cap W_i|
    \ge\frac{\sqrt{\beta}}{\pi}A\sqrt{u_i}.
    \label{eq:local_cardinality_bound}
\end{equation}
\end{theorem}
\begin{proof}
See Section~\ref{sec:proof_main_lower_bound}.
\end{proof}

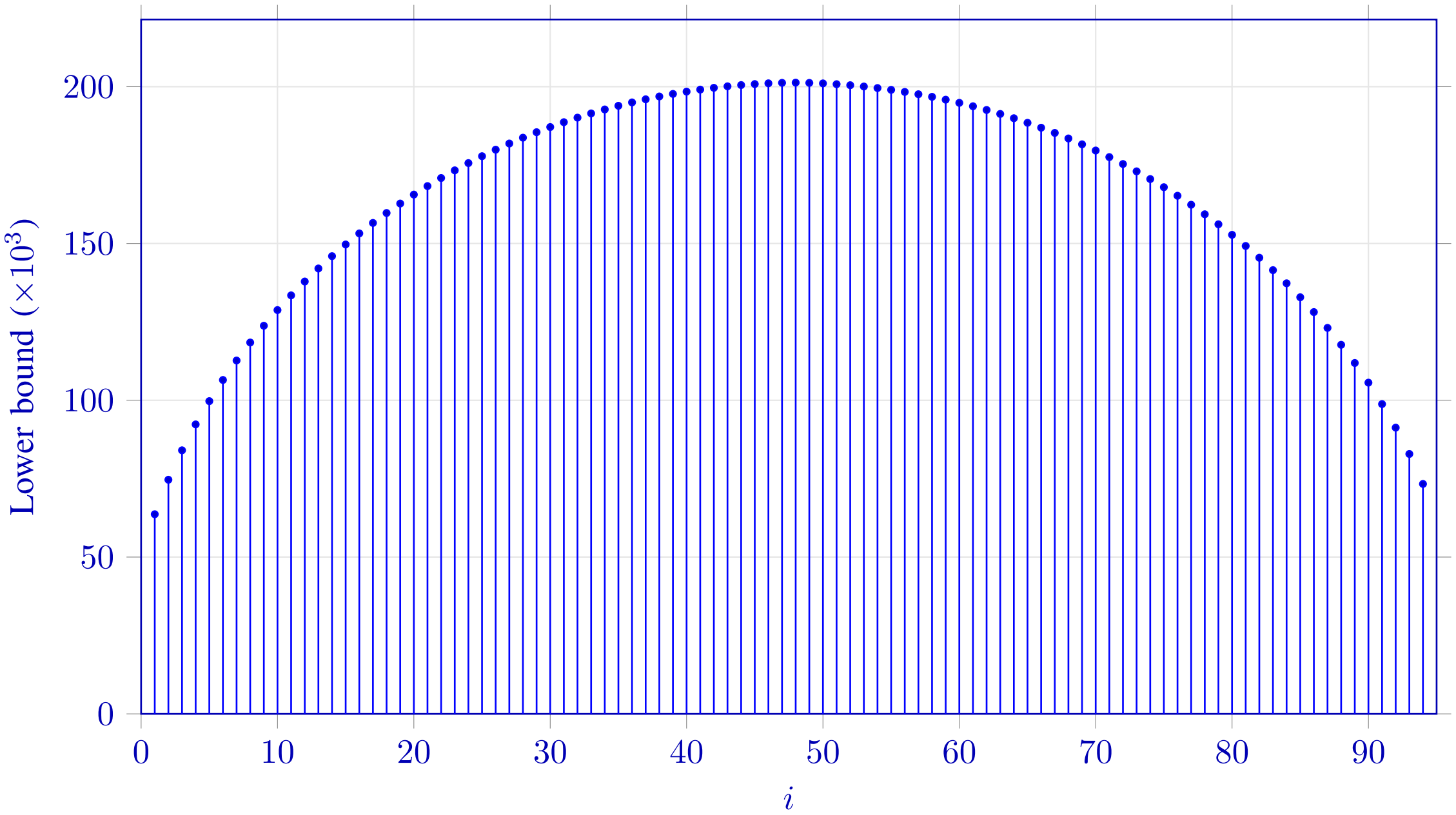
\begin{figure}
\centering
\begin{tikzpicture}
\begin{axis}[
    width=0.82\linewidth,
    height=0.48\linewidth,
    ycomb,
    mark=*,
    mark size=0.9pt,
    line width=0.5pt,
    blue!70!black,
    grid=major,
    grid style={gray!20},
    tick align=outside,
    xlabel={$i$},
    ylabel={Lower bound ($\times 10^3$)},
    ymin=0,
    xmin=0, xmax=95,
    xtick={0,10,...,90},
]
\addplot+[samples at={1,...,94}] {
    sqrt(0.4)/pi * 1000 * sqrt(
        1 - max(
            abs(-sqrt(0.9) + 0.02*(x-1)),
            abs(-sqrt(0.9) + 0.02*x)
        )^2
    )
};
\end{axis}
\end{tikzpicture}
\caption{Local lower bound on the number of support
points of $P_{X^\star}$ within the intervals $W_i$,
as given in \eqref{eq:local_cardinality_bound},
for $A=10^6$, $\delta = 0.1$, and $\beta = 0.4$.}
\label{fig:cardinality_lower_bounds}
\end{figure}

It is instructive to examine the dependence of the
lower bound in \eqref{eq:local_cardinality_bound}
on the location of the interval $W_i$.
As illustrated in Fig.~\ref{fig:cardinality_lower_bounds},
the lower bound is largest near the origin and
decreases towards the boundaries of $[-A,A]$.

\subsection{Upper Bounds on the Probability Masses of the CAID}
\label{sec:probability_mass_bounds}

In the previous section, we used the exponential
flatness of the optimal output pdf to establish
local lower bounds on the support cardinality of
$P_{X^\star}$. In this section, we show that the
exponential flatness can also be used to establish
upper bounds on the individual probability masses
of $P_{X^\star}$. This provides an alternative
approach to lower bounding the support cardinality.

\begin{prop}
\label{prop:local_probability_mass_bound}
Fix $\delta\in(0,1)$ and
\begin{equation}
    0<\beta<
    \left(\frac{4c_2}{c_1}\right)^{-1/3},
\end{equation}
where $c_1$ and $c_2$ are as defined in
Lemma~\ref{lem:comparison_inequalities}.
Then, there exists a constant $A_0>0$,
depending only on $\beta$ and $\delta$, such
that, for every $A\ge A_0$ and every
\begin{equation}
    t\in[-A\sqrt{1-\delta},A\sqrt{1-\delta}],
\end{equation}
we have that
\begin{equation}
    P_{X^\star}(\{t\})
    \le
    \frac{2\pi c^\star}
    {\sqrt{\beta}A^{1/3}
    \sqrt{1-\frac{t^2}{A^2}}}.
    \label{eq:local_probability_mass_bound}
\end{equation}
\end{prop}

\begin{proof}
Fix $\beta'$ and $\alpha$ such that
\begin{equation}
    \beta<\beta'<\alpha<
    \left(\frac{4c_2}{c_1}\right)^{-1/3}.
\end{equation}
Moreover, choose $\sigma>1$ sufficiently large
such that
\begin{equation}
    \kappa\beta'<\alpha,
\end{equation}
where $\kappa=\sigma^2/(\sigma^2-1)$.

For notational convenience, let
\begin{equation}
    u(t)=1-\frac{t^2}{A^2}.
\end{equation}
Note that, by assumption, $u(t)\ge\delta$.

We apply Lemma~\ref{lem:Gaussian_deconvolution}
with
\begin{align}
    a_0&=c^\star,\\
    M&=\rme,\\
    T&=\sqrt{\beta'u(t)}A^{1/3},\\
    r&=A^{1/2}.
\end{align}
The condition in
\eqref{eq:deconvolution_density_bound}
follows from \eqref{eq:optimal_density_upper}.

We next bound the two error terms in
\eqref{eq:Gaussian_deconvolution_bound}.

First, note that, for all sufficiently large $A$,
we have that $[t-r,t+r]\subseteq[-A,A]$.
Moreover, for every $y\in[t-r,t+r]$,
\begin{align}
    1-\frac{y^2}{A^2}
    &\ge 1-\frac{t^2}{A^2}
    -\frac{2r}{A}\\
    &=u(t)-2A^{-1/2}.
\end{align}
Consequently, by
Theorem~\ref{thm:exponential_approximation},
we have that
\begin{align}
    &\|f_{Y^\star}-c^\star\|_{2,[t-r,t+r]}^2
\le
    K_\alpha(c^\star)^2
    \exp\left(
    -\alpha A^{2/3}u(t)+2\alpha A^{1/6}
    \right).
\end{align}
Substituting the above bound into the expression
for $\epsilon_1$, we arrive at
\begin{align}
    \epsilon_1
    &\le
    \frac{\pi^{1/4}\sigma\sqrt{K_\alpha}}
    {\sqrt{s}}c^\star
    \exp\left(
    -\frac{\alpha-\kappa\beta'}{2}
    A^{2/3}u(t)+\alpha A^{1/6}
    \right).
\end{align}
Since $\alpha-\kappa\beta'>0$ and
$u(t)\ge\delta$, we have that
\begin{equation}
    \epsilon_1
    =o(c^\star A^{-1/3}),
    \label{eq:local_mass_first_error}
\end{equation}
uniformly over all $t$ under consideration.

To bound $\epsilon_2$, we use the Gaussian
tail bound
\begin{equation}
    Q(x)
    \le\frac{1}{2}\rme^{-x^2/2},
    \qquad x\ge0.
\end{equation}
Consequently,
\begin{align}
    \epsilon_2
    &\le
    \sqrt{2\pi}\sigma(1+\rme)c^\star
    \exp\left(
    \frac{\kappa\beta'}{2}A^{2/3}u(t)
    -\frac{A}{2s^2}
    \right)\\
    &\le
    \sqrt{2\pi}\sigma(1+\rme)c^\star
    \exp\left(
    \frac{\kappa\beta'}{2}A^{2/3}
    -\frac{A}{2s^2}
    \right),
\end{align}
where the last inequality follows from
$u(t)\le1$.
Therefore,
\begin{equation}
    \epsilon_2
    =o(c^\star A^{-1/3}),
    \label{eq:local_mass_second_error}
\end{equation}
uniformly over all $t$ under consideration.

Combining
\eqref{eq:Gaussian_deconvolution_bound},
\eqref{eq:local_mass_first_error}, and
\eqref{eq:local_mass_second_error},
we arrive at
\begin{align}
    P_{X^\star}(\{t\})
    &\le
    \frac{2\pi c^\star}
    {\sqrt{\beta'}A^{1/3}\sqrt{u(t)}}
    +o(c^\star A^{-1/3})\\
    &=\frac{(2\pi+o(1))c^\star}
    {\sqrt{\beta'}A^{1/3}\sqrt{u(t)}}\\
    &\le
    \frac{2\pi c^\star}
    {\sqrt{\beta}A^{1/3}\sqrt{u(t)}},
\end{align}
where the last inequality holds for all
sufficiently large $A$ since $\beta<\beta'$.
This concludes the proof.
\end{proof}

Using \eqref{eq:reference_density_scaling},
the upper bound in
\eqref{eq:local_probability_mass_bound}
is asymptotically of the form
\begin{equation}
    P_{X^\star}(\{t\})
    \le
    \frac{\pi+o(1)}
    {\sqrt{\beta}A^{4/3}
    \sqrt{1-\frac{t^2}{A^2}}}.
\end{equation}
This substantially improves previous upper bounds on the probability masses \cite{PoissonCardBounds}, which were of the form
\begin{equation}
    P_{X^*}(\{t \}) \le \rme^{-C(A)} = O \left( \frac{1}{A} \right).
\end{equation}
It is instructive to compare the bound in Proposition~\ref{prop:local_probability_mass_bound} with
the local cardinality bound in
Theorem~\ref{thm:local_cardinality_bound}.
While the latter guarantees a larger number of
support points near the origin, the former
guarantees smaller individual probability masses
near the origin. Both properties are consequences
of the exponential flatness of the optimal
output pdf.

\subsection{New Lower Bound on the Cardinality of the Support of $P_{X^\star}$}
\label{sec:lower_bound_A^{4/3}}

Before providing the main lower bound, it is instructive to understand how the sum $\sum_{i=1}^N\sqrt{u_i}$ behaves. 

\begin{lemma}\label{lem:riemann_sum_lower_bound}
Fix $\delta\in(0,1)$ and let $W_i$, $i=1,\ldots,N$,
and $u_i$ be as defined in \eqref{eq:local_weight_exponent}. Then,
\begin{equation}
    \lim_{A\to\infty}
    \frac{2}{A^{1/3}}\sum_{i=1}^N\sqrt{u_i}
    =
    \arcsin\sqrt{1-\delta}
    +\sqrt{\delta(1-\delta)}.
    \label{eq:riemann_sum_lower_bound}
\end{equation}
\end{lemma}
\begin{proof}
Let $b=\sqrt{1-\delta}$ and note that
\begin{equation}
    \sqrt{u_i}
    =\inf_{t\in W_i/A}\sqrt{1-t^2}.
\end{equation}
Since the intervals $W_i/A$ have length
$2A^{-1/3}$, and the length of the remaining
interval is less than $2A^{-1/3}$, it follows
from the convergence of lower Riemann sums that
\begin{align}
    \lim_{A\to\infty}
    \frac{2}{A^{1/3}}\sum_{i=1}^N\sqrt{u_i}
    &=\int_{-b}^{b}\sqrt{1-t^2}\rmd t\\
    &=\arcsin(b)+b\sqrt{1-b^2}.
\end{align}
Substituting $b=\sqrt{1-\delta}$ concludes the proof.
\end{proof}

We now have the main lower bound.

\begin{theorem}\label{thm:main}
Let $c_1$ and $c_2$ be as defined in
Lemma~\ref{lem:comparison_inequalities}.
Then,
\begin{equation}
    \liminf_{A\to\infty}
    \frac{|\supp(P_{X^\star})|}{A^{4/3}}
    \ge
    \frac{1}{4}
    \left(\frac{c_1}{4c_2}\right)^{1/6} \approx 0.163028.
\end{equation}
\end{theorem}

\begin{proof}[First proof of Theorem~\ref{thm:main}] Combining \eqref{eq:global_to_local_count} with
Theorem~\ref{thm:local_cardinality_bound},
we arrive at
\begin{align}
    |\supp(P_{X^\star})|
    &\ge\sum_{i=1}^N
    |\supp(P_{X^\star})\cap W_i|\\
    &\ge\frac{\sqrt{\beta}}{\pi}
    A\sum_{i=1}^N\sqrt{u_i}.
\end{align}

We are now ready to conclude the proof of the main
result. Combining
Theorem~\ref{thm:local_cardinality_bound},
Lemma~\ref{lem:riemann_sum_lower_bound}, and
\eqref{eq:global_to_local_count}, we arrive at
\begin{align}
    \liminf_{A\to\infty}
    \frac{|\supp(P_{X^\star})|}{A^{4/3}}
    &\ge
    \frac{\sqrt{\beta}}{\pi}
    \lim_{A\to\infty}
    \frac{1}{A^{1/3}}\sum_{i=1}^N\sqrt{u_i}\\
    &=\frac{\sqrt{\beta}}{2\pi}
    \left(
    \arcsin\sqrt{1-\delta}
    +\sqrt{\delta(1-\delta)}
    \right).
    \label{eq:global_cardinality_bound}
\end{align}
Since the above inequality holds for every
$\delta\in(0,1)$ and
\begin{equation}
    0<\beta<
    \left(\frac{4c_2}{c_1}\right)^{-1/3},
\end{equation}
letting $\delta\downarrow0$ and
$\beta\uparrow(4c_2/c_1)^{-1/3}$, we obtain
\begin{align}
    \liminf_{A\to\infty}
    \frac{|\supp(P_{X^\star})|}{A^{4/3}}
    &\ge
    \frac{1}{4}
    \left(\frac{c_1}{4c_2}\right)^{1/6}.
\end{align}
This concludes the proof of
Theorem~\ref{thm:main}.
\end{proof}

\begin{proof}[Second proof of Theorem~\ref{thm:main}]
Fix $\delta\in(0,1)$ and
\begin{equation}
    0<\beta<
    \left(\frac{4c_2}{c_1}\right)^{-1/3}.
\end{equation}
For notational convenience, let
\begin{equation}
    W_\delta=
    [-A\sqrt{1-\delta},A\sqrt{1-\delta}].
\end{equation}

By Proposition~\ref{prop:local_probability_mass_bound},
for all sufficiently large $A$ and every
$t\in W_\delta$, we have that
\begin{equation}
    1\ge
    \frac{\sqrt{\beta}A^{1/3}}{2\pi c^\star}
    \sqrt{1-\frac{t^2}{A^2}}P_{X^\star}(\{t\}).
\end{equation}
Consequently,
\begin{align}
    |\supp(P_{X^\star})|
    &\ge
    \sum_{t\in\supp(P_{X^\star})\cap W_\delta}1\\
    &\ge
    \frac{\sqrt{\beta}A^{1/3}}{2\pi c^\star}
    \sum_{t\in\supp(P_{X^\star})\cap W_\delta}
    \sqrt{1-\frac{t^2}{A^2}}
    P_{X^\star}(\{t\})\\
    &=
    \frac{\sqrt{\beta}A^{1/3}}{2\pi c^\star}
    \bbE\left[
    \sqrt{1-\frac{(X^\star)^2}{A^2}}
    \mathbf{1}_{W_\delta}(X^\star)
    \right].
    \label{eq:cardinality_via_probability_mass}
\end{align}

By Lemma~\ref{lem:asymptotic_uniformity}, we have
that
\begin{align}
    &\lim_{A\to\infty}
    \bbE\left[
    \sqrt{1-\frac{(X^\star)^2}{A^2}}
    \mathbf{1}_{W_\delta}(X^\star)
    \right]=
    \frac{1}{2}
    \int_{-\sqrt{1-\delta}}^{\sqrt{1-\delta}}
    \sqrt{1-u^2}\rmd u,
\end{align}
where we have used the fact that the points of
discontinuity of the integrand have zero
probability under the uniform distribution.

Therefore, dividing both sides of
\eqref{eq:cardinality_via_probability_mass}
by $A^{4/3}$, we arrive at
\begin{align}
    \liminf_{A\to\infty}
    \frac{|\supp(P_{X^\star})|}{A^{4/3}}
    &\ge
    \frac{\sqrt{\beta}}{2\pi}
    \int_{-\sqrt{1-\delta}}^{\sqrt{1-\delta}}
    \sqrt{1-u^2}\rmd u,
\end{align}
where we have used
\eqref{eq:reference_density_scaling}.

Finally, letting $\delta\downarrow0$ and using
\begin{equation}
    \int_{-1}^1\sqrt{1-u^2}\rmd u
    =\frac{\pi}{2},
\end{equation}
we obtain
\begin{equation}
    \liminf_{A\to\infty}
    \frac{|\supp(P_{X^\star})|}{A^{4/3}}
    \ge\frac{\sqrt{\beta}}{4}.
\end{equation}
Letting $\beta\uparrow(4c_2/c_1)^{-1/3}$
concludes the proof.
\end{proof}

A few remarks are in order:
\begin{itemize}
\item The proof improves the previous lower bound of order $A \sqrt{\log(A)}$ shown in \cite{improvedBoundsGaussianAmplitude} to a lower bound of order $A^{4/3}$.
    \item Both proofs rely on the same starting point, which is the
exponential flatness of the optimal output pdf
established in
Theorem~\ref{thm:exponential_approximation}.
    \item The first proof uses the spectral properties
of localized Toeplitz moment matrices to establish
lower bounds on the number of support points
within individual intervals. The second proof
uses Gaussian deconvolution to establish upper
bounds on the individual probability masses. Interestingly, both approaches yield the same
asymptotic lower bound, including the same
multiplicative constant.
\item It is interesting to note that both bounds actually show that for every $\delta \in (0,1)$
\begin{equation}
   \liminf_{A \to \infty} \frac{|\supp(P_{X^\star}) \cap  [-(1-\delta) A, (1-\delta) A] |}{A^{4/3}} >0.
\end{equation}
In other words, the number of support points within any fixed fractional interior of $[-A,A]$ grows at least as fast as $A^{4/3}$.

\end{itemize}

\section{Proof of Theorem~\ref{thm:exponential_approximation}:
Exponential Flatness of the Optimal Output Distribution}
\label{sec:optimal_output_approximation}

The following argument uses exponential conjugation,
a technique commonly employed in the analysis of
heat semigroups; see, for example,
\cite{davies1989heat}. Recall that our objective is to control the weighted
approximation error defined in
\eqref{eq:weighted_approximation_error}, that is,
\begin{equation}
    \cE(\chi)
    =\int_{-A}^A
    \chi(y)(f_{Y^\star}(y)-c^\star)g(y)\rmd y.
\end{equation}
We begin by establishing a bound on $\cE(\chi)$
for a general class of weight functions.

\begin{lemma}\label{lem:weighted_approximation}
Let $\chi$ be a nonnegative measurable function
on $[-A,A]$ satisfying
\begin{equation}
    \chi(y)\le\rme^{A-|y|},
    \qquad y\in[-A,A].
    \label{eq:chi_boundary_bound}
\end{equation}
Then,
\begin{equation}
    \cE(\chi)\le (B_1+B_2)c^\star+J_3,
    \label{eq:weighted_approximation_bound}
\end{equation}
where
\begin{align}
    B_1&=8\left(\sqrt{\rme}
    (1-Q(1))-\frac{1}{2}\right),\\
    B_2&=2\sqrt{\rme}(1+\rme)(3+\sqrt{6}),\\
    J_3&=\int_{-A}^A g(y)R_\chi(y)\rmd y,
\end{align}
and
\begin{align}
    R_\chi(y)
    &=\int_{-A}^A
    (\chi(x)-\chi(y))\phi(y-x)\rmd\mu(x),\\
    \rmd\mu(x)
    &=c^\star\mathbf{1}_{[-A,A]}(x)\rmd x
    -\rmd P_{X^\star}(x).
\end{align}
\end{lemma}

\begin{proof}
By the definition of $\mu$, we have that
\begin{align}
    \int_{-A}^A\chi(x)\bbE[g(x+Z)]\rmd\mu(x)
    &=c^\star\underbrace{\int_{-A}^A
    \chi(x)\bbE[g(x+Z)]\rmd x}_{\ge0}
    \nonumber\\
    &\qquad-\underbrace{\int_{-A}^A
    \chi(x)\bbE[g(x+Z)]\rmd P_{X^\star}(x)}_{=0}\\
    &\ge0,
\end{align}
where the inequality follows from the nonnegativity
of $\chi$ and the KKT conditions in
\eqref{eq:KKT_g_inequality} and
\eqref{eq:KKT_g_equality}.
Consequently, by Fubini's theorem,
\begin{align}
    0
    &\le\int_{-A}^A
    \chi(x)\bbE[g(x+Z)]\rmd\mu(x)\\
    &=\int_{\bbR}g(y)(\phi*(\chi\mu))(y)\rmd y,
    \label{eq:weighted_KKT_convolution}
\end{align}
where $\chi\mu$ denotes the signed measure defined by
$\rmd(\chi\mu)(x)=\chi(x)\rmd\mu(x)$.
The application of Fubini's theorem is justified
by the boundedness of $\chi$, the compact support
of $\mu$, and the bounds on $g$ in
Lemma~\ref{lem:properties_optimal_output}.

For notational convenience, let
\begin{align}
    F(y)&=(\phi*\mu)(y),\\
    q_A(y)&=Q(A-y)
    +Q(A+y).
\end{align}
By the definition of $\mu$, we have that
\begin{align}
    F(y)
    &=c^\star\int_{-A}^A\phi(y-x)\rmd x
    -f_{Y^\star}(y)\\
    &=c^\star(1-q_A(y))-f_{Y^\star}(y).
    \label{eq:F_representation}
\end{align}
Moreover, by the definition of the commutator $R_\chi$, for every
$y\in[-A,A]$,
\begin{align}
    (\phi*(\chi\mu))(y)
    &=\chi(y)F(y)+R_\chi(y)\\
    &=-\chi(y)(f_{Y^\star}(y)-c^\star)
    \nonumber\\
    &\quad-c^\star\chi(y)q_A(y)+R_\chi(y),
\end{align}
where the last equality follows from
\eqref{eq:F_representation}.

Substituting the above identity into
\eqref{eq:weighted_KKT_convolution} and rearranging,
we arrive at
\begin{equation}
    \cE(\chi)\le J_1+J_2+J_3,
    \label{eq:weighted_three_terms}
\end{equation}
where
\begin{align}
    J_1&=c^\star\left|
    \int_{-A}^A\chi(y)g(y)q_A(y)\rmd y
    \right|,\\
    J_2&=\left|
    \int_{|y|>A}
    g(y)(\phi*(\chi\mu))(y)\rmd y
    \right|.
\end{align}
It remains to establish bounds on $J_1$ and $J_2$.

\medskip
\noindent\textit{Bound on $J_1$:}
Using the fact that
$q_A(y)\le2Q(A-|y|)$ on $[-A,A]$,
we have that
\begin{align}
    J_1
    &\le c^\star\int_{-A}^A
    \chi(y)|g(y)|q_A(y)\rmd y\\
    &\le4c^\star\int_{-A}^A
    \rme^{A-|y|}
    Q(A-|y|)\rmd y\\
    &\le8c^\star\int_0^\infty
    \rme^tQ(t)\rmd t\\
    &=B_1c^\star,
    \label{eq:weighted_J1_bound}
\end{align}
where the second inequality follows from
\eqref{eq:chi_boundary_bound}, the KKT conditions \eqref{eq:g_upper}--\eqref{eq:g_lower}, and the bound~\eqref{eq:def_b0}; and the last equality follows from
\begin{align}
    \int_0^\infty\rme^tQ(t)\rmd t
    &=-\frac{1}{2}
    +\int_0^\infty\rme^t\phi(t)\rmd t\\
    &=\sqrt{\rme}(1-Q(1))
    -\frac{1}{2},
    \label{eq:weighted_Gaussian_tail_integral}
\end{align}
which follows via integration by parts and
completing the square.

For future use, we also note that
\begin{align}
    \int_{-A}^A\chi(y)q_A^2(y)\rmd y
    &\le8\int_0^\infty
    \rme^tQ^2(t)\rmd t\\
    &\le4\int_0^\infty
    \rme^tQ(t)\rmd t\\
    &=\frac{B_1}{2},
    \label{eq:weighted_q_bound}
\end{align}
where the second inequality follows from the fact
that $Q(t)\le1/2$ for every $t\ge0$.

\medskip
\noindent\textit{Bound on $J_2$:}
For every $t\ge0$ and $s\in\{-1,1\}$, we have that
\begin{align}
    |(\phi*(\chi\mu))(s(A+t))|
    &\le\int_{-A}^A
    \rme^{A-sx}\phi(A+t-sx)
    \left(c^\star\rmd x+\rmd P_{X^\star}(x)\right)\\
    &=\rme^{1/2-t}\int_{-A}^A
    \phi(A+t-1-sx)
    \left(c^\star\rmd x+\rmd P_{X^\star}(x)\right)\\
    &\le\rme^{1/2-t}
    \left(c^\star+f_{Y^\star}(s(A+t-1))\right)\\
    &\le(1+\rme)c^\star\rme^{1/2-t}, \label{eq:bound_abs_conv_phi_chi}
\end{align}
where the first inequality follows from
the definition of $\mu$ and the fact that
$\chi(x)\le\rme^{A-sx}$; the equality follows
by completing the square; and the last inequality
follows from \eqref{eq:optimal_density_upper}.
Consequently,
\begin{align}
    J_2
    &\le\int_0^\infty\sum_{s\in\{-1,1\}}
    |g(s(A+t))|
    |(\phi*(\chi\mu))(s(A+t))|\rmd t\\
    &\le2(1+\rme)c^\star
    \int_0^\infty
    \left(2+\frac{t^2}{2}+\sqrt{6}t\right)
    \rme^{1/2-t}\rmd t\\
    &=2\sqrt{\rme}(1+\rme)(3+\sqrt{6})c^\star\\
    &=B_2c^\star,
    \label{eq:weighted_J2_bound}
\end{align}
where the second inequality follows from~\eqref{eq:g_tail} and~\eqref{eq:bound_abs_conv_phi_chi}.

Substituting \eqref{eq:weighted_J1_bound}
and \eqref{eq:weighted_J2_bound} into
\eqref{eq:weighted_three_terms} concludes the proof.
\end{proof}

Note that the contributions of $J_1$ and $J_2$
to the weighted approximation error are of order
$O(c^\star)$, independently of the choice of
$\chi$ satisfying \eqref{eq:chi_boundary_bound}.
Thus, it remains to control the term $J_3$.
The next lemma provides such a bound for the family
of exponential weight functions defined in
\eqref{eq:weight_family}.

\begin{lemma}\label{lem:commutator_bound}
Let $\Lambda=\Lambda(A)>0$ be such that
\begin{equation}
    \log A=o(\Lambda),\qquad \Lambda=o(A),
\end{equation}
and let $\chi_\Lambda$ be as defined in
\eqref{eq:weight_family}.
Then, the term $J_3$ in
Lemma~\ref{lem:weighted_approximation} satisfies
\begin{align}
    |J_3|
    &\le\left(2\sqrt{\frac{c_2}{c_1}}+o(1)\right)
    \frac{\Lambda^{3/2}}{A}\cE(\chi_\Lambda)
    +O\left(
    \frac{\Lambda^{3/2}}{A}
    \sqrt{c^\star\cE(\chi_\Lambda)}
    \right),
    \label{eq:commutator_J3_bound}
\end{align}
where $c_1$ and $c_2$ are as defined in
Lemma~\ref{lem:comparison_inequalities}.
\end{lemma}

\begin{proof}
For notational convenience, let $\chi=\chi_\Lambda$.
Recall that the signed measure $\mu$ in
Lemma~\ref{lem:weighted_approximation} is given by
\begin{equation}
    \rmd\mu(x)=c^\star\mathbf{1}_{[-A,A]}(x)\rmd x
    -\rmd P_{X^\star}(x).
\end{equation}
By Lemma~\ref{lem:capacity_bounds}, we have that
\begin{align}
    \|\mu\|_{\rm TV}
    &\le 2Ac^\star+1\\
    &\le 2.
\end{align}
Consequently, applying
Lemma~\ref{lem:Gaussian_commutator}, we arrive at
\begin{align}
    \|\chi^{-1/2}R_\chi\|_{2,[-A,A]}
    &\le(2+o(1))\frac{\Lambda^{3/2}}{A} \left(
    \|\chi^{1/2}(\phi*\mu)\|_2
    +\frac{2}{A}\right).
    \label{eq:commutator_application}
\end{align}

We next bound $\|\chi^{1/2}(\phi*\mu)\|_2$
in terms of $\cE(\chi)$.
Using \eqref{eq:F_representation}, we have that
\begin{align}
    \|\chi^{1/2}(\phi*\mu)\|_{2,[-A,A]}
    &\le
    \|\chi^{1/2}(f_{Y^\star}-c^\star)\|_{2,[-A,A]}
    +c^\star\|\chi^{1/2}q_A\|_{2,[-A,A]}\\
    &\le
    \sqrt{c_2c^\star\cE(\chi)}
    +c^\star\sqrt{\frac{B_1}{2}},
\end{align}
where the last inequality follows from
\eqref{eq:comparison_density} and
\eqref{eq:weighted_q_bound}. Note that the latter
bound is applicable since $\Lambda=o(A)$ implies
that $\chi$ satisfies \eqref{eq:chi_boundary_bound}
for all sufficiently large $A$.

Moreover, since $\chi(y)\le1$ outside $[-A,A]$,
for every $u\ge0$, we have that
\begin{align}
    &|\chi^{1/2}(\pm(A+u))
    (\phi*\mu)(\pm(A+u))|
    \le c^\star\left(
    Q(u)+\rme^{1-u^2/2}
    \right),
\end{align}
where we have used the definition of $\mu$ and
\eqref{eq:optimal_density_tails}.
Consequently,
\begin{equation}
    \|\chi^{1/2}(\phi*\mu)\|_{2,[-A,A]^c}
    =O(c^\star).
\end{equation}
Combining the above bounds, we arrive at
\begin{equation}
    \|\chi^{1/2}(\phi*\mu)\|_2
    \le\sqrt{c_2c^\star\cE(\chi)}+O(c^\star).
    \label{eq:weighted_convolution_norm}
\end{equation}

Finally, by the Cauchy--Schwarz inequality,
we have that
\begin{align}
    |J_3|
    &=\left|\int_{-A}^A
    \chi^{1/2}(y)g(y)
    \chi^{-1/2}(y)R_\chi(y)\rmd y\right|\\
    &\le\|\chi^{1/2}g\|_{2,[-A,A]}
    \|\chi^{-1/2}R_\chi\|_{2,[-A,A]}\\
    &\le\sqrt{\frac{\cE(\chi)}{c_1c^\star}}
    (2+o(1))\frac{\Lambda^{3/2}}{A}
    \left(
    \sqrt{c_2c^\star\cE(\chi)}+O(c^\star)
    \right)\\
    &=\left(2\sqrt{\frac{c_2}{c_1}}+o(1)\right)
    \frac{\Lambda^{3/2}}{A}\cE(\chi)
    +O\left(
    \frac{\Lambda^{3/2}}{A}
    \sqrt{c^\star\cE(\chi)}
    \right),
\end{align}
where the second inequality follows from
\eqref{eq:comparison_g},
\eqref{eq:commutator_application},
\eqref{eq:weighted_convolution_norm},
and the fact that $1/A=O(c^\star)$.
This concludes the proof.
\end{proof}

We are now ready to establish the weighted
approximation bound in
Lemma~\ref{lem:exponential_weight}.

\begin{proof}[Proof of Lemma~\ref{lem:exponential_weight}]
First, note that, for every $y\in[-A,A]$,
\begin{align}
    \chi_\Lambda(y)
    &\le\exp\left(\frac{2\Lambda}{A}(A-|y|)\right)\\
    &\le\rme^{A-|y|},
\end{align}
where the last inequality holds for all sufficiently
large $A$ since $\Lambda=o(A)$.
Thus, applying Lemma~\ref{lem:weighted_approximation},
we arrive at
\begin{align}
    \cE(\chi_\Lambda)
    &\le(B_1+B_2)c^\star+J_3\\
    &\le(B_1+B_2)c^\star+|J_3|\\
    &\le(B_1+B_2)c^\star
    \nonumber\\
    &\quad+\left(2\sqrt{\frac{c_2}{c_1}}+o(1)\right)
    \frac{\Lambda^{3/2}}{A}\cE(\chi_\Lambda)
    \nonumber\\
    &\quad+O\left(
    \frac{\Lambda^{3/2}}{A}
    \sqrt{c^\star\cE(\chi_\Lambda)}
    \right),
\end{align}
where the last inequality follows from
Lemma~\ref{lem:commutator_bound}.
\end{proof}

\section{Local Best Approximation by Gaussian Mixtures}
\label{sec:Local_Atom_Counting_Princtiple}

One of the key tools in establishing the lower bound
on the cardinality of the support in
\cite{improvedBoundsGaussianAmplitude} was a result concerning
the best approximation of a uniform distribution
by a finite mixture of wrapped Gaussian distributions.
More specifically, in \cite[Thm.~2]{improvedBoundsGaussianAmplitude},
it was shown that if $X$ is a discrete random variable
with $K>1$ support points, then
\begin{equation}
    \chi^2\left(
    P_{\langle X+Z\rangle_A}
    \middle\|
    P_{\langle U+Z\rangle_A}
    \right)
    \ge\frac{1}{2}
    \rme^{-\frac{4\pi^2K^2}{A^2}},
    \label{eq:past_best_approximation}
\end{equation}
where $U$ is uniformly distributed on $[-A,A]$,
$Z$ is a standard normal random variable independent
of $X$ and $U$, and $\langle\cdot\rangle_A$ denotes
the wrapping operation onto $[-\pi,\pi)$, defined as
\begin{equation}
    \langle t\rangle_A
    =\frac{\pi}{A}
    \left(t-2A\left\lfloor\frac{t+A}{2A}\right\rfloor\right).
\end{equation}
Recall that the $\chi^2$-divergence is defined as
\begin{equation}
    \chi^2(P\|Q)
    =\int\left(\frac{\rmd P}{\rmd Q}-1\right)^2\rmd Q,
\end{equation}
provided that $P$ is absolutely continuous with
respect to $Q$, and is infinite otherwise.

The result in \eqref{eq:past_best_approximation}
provides a lower bound on how well the uniform
distribution on the circle can be approximated
by a mixture of $K$ wrapped Gaussian distributions.

In this section, we develop a local counterpart
of the above result. More specifically, consider
$Y=X+Z$, where $Z$ is a standard normal random
variable independent of $X$. Given an interval
$W=[x_0-L,x_0+L)$ and a constant $a_0>0$, we are
interested in establishing lower bounds on the
normalized quadratic approximation error
\begin{equation}
    \frac{1}{2La_0^2}
    \int_W(f_Y(y)-a_0)^2\rmd y
    \label{eq:local_approximation_error}
\end{equation}
in terms of the number of support points of $P_X$
within $W$.

The key distinction between our approach and that
in \cite{improvedBoundsGaussianAmplitude} is that we consider
an approximation problem on an individual interval
rather than on the entire circle. In particular,
we only impose a restriction on the number of
support points of $P_X$ within $W$, while the
number of support points outside $W$ need not
be finite.

To establish such approximation bounds, we develop
a local version of the trigonometric moment method
used in \cite{improvedBoundsGaussianAmplitude}.
The key idea is to relate the local approximation
error to the spectral properties of a suitably
constructed moment matrix whose rank is controlled
by the number of support points of $P_X$ within $W$.

\subsection{Spectral Counting Principle}

Let $T\succeq0$ be an $N\times N$ Hermitian matrix
with eigenvalues
$0\le\lambda_1(T)\le\cdots\le\lambda_N(T)$.
Given $a>0$ and an integer $1\le r\le N$,
define the \emph{lower spectral discrepancy}
\begin{equation}\label{eq:D}
    \cD_r(T;a)
    :=\left[1-\frac{1}{ar}
    \sum_{j=1}^{r}\lambda_j(T)\right]_+.
\end{equation}
The quantity $\cD_r(T;a)$ measures the extent to
which the average of the $r$ smallest eigenvalues
of $T$ falls below $a$. 

By Ky Fan's variational principle
\cite[Cor.~4.3.39]{horn2013matrix}, we have that
\begin{equation}
    \sum_{j=1}^{r}\lambda_j(T)
    =
    \min_{\substack{\Pi^2=\Pi=\Pi^*\\
    {\rm rank}(\Pi)=r}}
    \Tr(\Pi T).
    \label{eq:Ky_Fan_variational}
\end{equation}
Consequently, the lower spectral discrepancy admits
the following equivalent representation:
\begin{equation}
    \cD_r(T;a)
    =
    \sup_{\substack{\Pi^2=\Pi=\Pi^*\\
    {\rm rank}(\Pi)=r}}
    \left[1-\frac{\Tr(\Pi T)}{ar}\right]_+.
    \label{eq:variational_discrepancy}
\end{equation}
This representation will be useful in establishing
upper bounds on $\cD_r(T;a)$.

Note that $0\le\cD_r(T;a)\le1$ and that
$\cD_r(T;a)=1$ if and only if the $r$ smallest
eigenvalues of $T$ are zero.
This observation leads to the following spectral
counting principle.

\begin{lemma}[Spectral counting principle]
\label{lem:spectral}
Let $T\succeq0$ be an $N\times N$ Hermitian matrix
with rank at most $k$. If, for some $a>0$ and
integer $1\le r\le N$,
\begin{equation}\label{eq:specth}
    \cD_r(T;a)<1,
\end{equation}
then
\begin{equation}\label{eq:spectcon}
    k\ge N-r+1.
\end{equation}
\end{lemma}

\begin{proof}
Suppose that $k\le N-r$. Then, the nullspace of $T$
has dimension at least $r$. Consequently,
$\lambda_1(T)=\cdots=\lambda_r(T)=0$, which implies
that $\cD_r(T;a)=1$, contradicting \eqref{eq:specth}.
\end{proof}

In particular, note that for $r=1$,
the condition $\cD_1(T;a)<1$ implies that $T$
has full rank.

\subsection{Localized Toeplitz Moment Matrices}

To relate the number of support points of a
distribution within an interval to the spectral
counting principle in Lemma~\ref{lem:spectral},
we introduce the following localized moment matrix.

\begin{definition}\label{def:Moment_Gaussian_matrix}
Let $X$ be a random variable with distribution $P_X$.
Fix $x_0\in\bbR$, $L>1$, and let
\begin{equation}
    W=[x_0-L,x_0+L).
\end{equation}
Choose a localization scale $1\le l<L$,
an integer $n\ge0$, and $\sigma>0$.
Define
\begin{align}
    \omega&=\frac{\pi}{l},\\
    v_n(t)&=(1,\rme^{\rmi\omega t},\ldots,
    \rme^{\rmi n\omega t})^{\mathsf T},\\
    w(t)&=(\mathbf{1}_{[-l,l]}*\phi_\sigma)(t).
\end{align}
The localized $(n+1)\times(n+1)$ Gaussian Toeplitz
moment matrix is defined as
\begin{equation}\label{eq:Tw}
    T_{n,W}^{(w)}
    :=\int_W w(x-x_0)v_n(x-x_0)
    v_n(x-x_0)^*\rmd P_X(x).
\end{equation}
\end{definition}

The weight function $w$ is a Gaussian-smoothed
version of the indicator function of $[-l,l]$.
The introduction of this weight serves two purposes.
First, it reduces the contribution of the input
distribution near and outside the boundaries of
the interval $W$. Second, Gaussian smoothing will
allow us to relate the moment matrix of the input
distribution to the pdf of the output distribution.

We next establish several properties of the moment
matrix in Definition~\ref{def:Moment_Gaussian_matrix}.

\begin{lemma}\label{lem:moment_properties}
Let $T_{n,W}^{(w)}$ be as defined in
Definition~\ref{def:Moment_Gaussian_matrix}.
Then, the following properties hold:
\begin{itemize}
    \item The matrix $T_{n,W}^{(w)}$ is Hermitian,
    positive semidefinite, and Toeplitz.

    \item The rank of $T_{n,W}^{(w)}$ satisfies
    \begin{equation}
        {\rm rank}(T_{n,W}^{(w)})
        \le|\supp(P_X)\cap W|.
        \label{eq:moment_rank_bound}
    \end{equation}

    \item The functions $w$ and $v_n$ satisfy
    \begin{equation}
        \int_{\bbR}w(t)v_n(t)v_n(t)^*\rmd t
        =2lI_{n+1}.
        \label{eq:moment_identity}
    \end{equation}
\end{itemize}
\end{lemma}

\begin{proof}
The fact that $T_{n,W}^{(w)}$ is Hermitian and
positive semidefinite follows from the fact that
$w$ is nonnegative and that $v_n(t)v_n(t)^*$
is Hermitian and positive semidefinite for every
$t\in\bbR$.
Moreover, indexing the entries of $T_{n,W}^{(w)}$
by $j,k=0,\ldots,n$, we have that
\begin{equation}
    [T_{n,W}^{(w)}]_{j,k}
    =\int_W w(x-x_0)
    \rme^{\rmi(j-k)\omega(x-x_0)}\rmd P_X(x).
\end{equation}
Since the entries depend on $j$ and $k$ only
through their difference, the matrix is Toeplitz.

To establish \eqref{eq:moment_rank_bound},
suppose that
$\supp(P_X)\cap W=\{x_1,\ldots,x_k\}$,
and let $p_i=P_X(\{x_i\})$. Then,
\begin{equation}
    T_{n,W}^{(w)}
    =\sum_{i=1}^k p_iw(x_i-x_0)
    v_n(x_i-x_0)v_n(x_i-x_0)^*.
\end{equation}
Since each summand has rank at most one,
we arrive at
\begin{equation}
    {\rm rank}(T_{n,W}^{(w)})\le k.
\end{equation}
This establishes \eqref{eq:moment_rank_bound}
when $\supp(P_X)\cap W$ is finite.
Otherwise, the bound holds trivially.

Finally, to establish \eqref{eq:moment_identity},
note that, for every $j,k=0,\ldots,n$,
\begin{align}
    \int_{\bbR}w(t)\rme^{\rmi(j-k)\omega t}\rmd t  &=\int_{-l}^l\int_{\bbR}
    \phi_\sigma(t-u)\rme^{\rmi(j-k)\omega t}
    \rmd t\rmd u\\
    &=\rme^{-\frac{\sigma^2(j-k)^2\omega^2}{2}}
    \int_{-l}^l\rme^{\rmi(j-k)\omega u}\rmd u\\
    &=2l\mathbf{1}_{\{j=k\}},
\end{align}
where the first equality follows from the definition
of $w$ and Fubini's theorem; the second equality
follows from the characteristic function of a Gaussian
random variable; and the last equality follows from
the orthogonality of the complex exponentials
on $[-l,l]$.
This concludes the proof.
\end{proof}

An important consequence of
\eqref{eq:moment_rank_bound} is that the number
of support points of $P_X$ within $W$ can be
lower-bounded by controlling the spectral discrepancy
of $T_{n,W}^{(w)}$.
More specifically, combining
Lemmas~\ref{lem:spectral} and
\ref{lem:moment_properties}, we arrive at the
following local atom counting principle.

\begin{prop}[Local atom counting principle]
\label{prop:local_atom_count}
Let $T_{n,W}^{(w)}$ be as defined in
Definition~\ref{def:Moment_Gaussian_matrix}.
Suppose that, for some $a>0$ and integer
$1\le r\le n+1$,
\begin{equation}
    \cD_r(T_{n,W}^{(w)};a)<1.
\end{equation}
Then,
\begin{equation}
    |\supp(P_X)\cap W|\ge n-r+2.
    \label{eq:local_atom_count}
\end{equation}
\end{prop}

\begin{proof}
By Lemma~\ref{lem:moment_properties},
$T_{n,W}^{(w)}$ is an $(n+1)\times(n+1)$
Hermitian positive semidefinite matrix.
Consequently,
\begin{equation}
    |\supp(P_X)\cap W|
    \ge{\rm rank}(T_{n,W}^{(w)})
    \ge n-r+2,
\end{equation}
where the first inequality follows from
\eqref{eq:moment_rank_bound} and the second
inequality follows from Lemma~\ref{lem:spectral}.
\end{proof}

\subsection{Local Best Approximation Bounds}

We are now ready to establish lower bounds on
the approximation error in
\eqref{eq:local_approximation_error}.
To this end, we first establish a connection
between the approximation error of the output
pdf and the lower spectral discrepancy of the
moment matrix associated with the input distribution.

The motivation for this connection comes from
\eqref{eq:moment_identity}. In particular, the
reference matrix obtained by integrating against
a constant density $a_0$ over the entire real
line is given by
\begin{equation}
    a_0\int_{\bbR}w(t)v_n(t)v_n(t)^*\rmd t
    =2la_0I_{n+1}.
\end{equation}
Thus, the lower spectral discrepancy evaluated
at $a=2la_0$ measures the extent to which the
average of the $r$ smallest eigenvalues of
$T_{n,W}^{(w)}$ falls below that of this
reference matrix.

The next proposition shows how this discrepancy
can be controlled in terms of the approximation
error of the output pdf and two additional terms
that account for the localization of the
approximation problem.

\begin{prop}\label{prop:three_term_bound}
Let $T_{n,W}^{(w)}$ be as in
Definition~\ref{def:Moment_Gaussian_matrix}
with $\sigma>1$.
Suppose that $Y=X+Z$, where $Z\sim\cN(0,1)$
is independent of $X$. Moreover, suppose that
for some $a_0,M>0$ and $\eta\ge0$,
\begin{align}
    \int_W(f_Y(y)-a_0)^2\rmd y
    &\le 2L\eta^2a_0^2,
    \label{eq:local_flatness_assumption}\\
    f_Y(y)&\le Ma_0,\qquad y\in\bbR.
    \label{eq:global_density_assumption}
\end{align}
Then, for any integer $1\le r\le n+1$,
\begin{equation}
    \cD_r(T_{n,W}^{(w)};2la_0)
    \le\varepsilon_1+\varepsilon_2+\varepsilon_3,
    \label{eq:three_term_bound}
\end{equation}
where
\begin{align}
    \varepsilon_1
    &=\frac{n+1}{r}
    \frac{Q(\tau/\sigma)}{2la_0},\\
    \varepsilon_2
    &=(1+M)
    \sqrt{\frac{(2n+1)(n+1)}{r}}
    \frac{s}{l}\phi\left(\frac{\tau}{s}\right)
    \rme^{\frac{\kappa n^2\omega^2}{2}},\\
    \varepsilon_3
    &=\eta
    \sqrt{\frac{(2n+1)(n+1)L}{lr}}
    \rme^{\frac{\kappa n^2\omega^2}{2}},
\end{align}
and
\begin{equation}
    \tau=L-l,\qquad
    s=\sqrt{\sigma^2-1},\qquad
    \kappa=\frac{\sigma^2}{\sigma^2-1}.
\end{equation}
\end{prop}

\begin{proof}
See Appendix~\ref{app:prop:three_term_bound}.
\end{proof}

A few remarks about Proposition~\ref{prop:three_term_bound}
are in order:
\begin{itemize}
    \item The term $\varepsilon_1$ accounts for
    the contribution of the input distribution
    outside the interval $W$.

    \item The terms $\varepsilon_2$ and $\varepsilon_3$ account for
    the approximation error of the output pdf
    outside and within the interval $W$, respectively.

\end{itemize}

\begin{corollary}[Local best approximation by Gaussian mixtures]
\label{cor:local_best_approximation}
Let $Y=X+Z$, where $Z\sim\cN(0,1)$ is independent
of $X$. Let $W$, $L$, $l$, and $\sigma>1$ be as in
Definition~\ref{def:Moment_Gaussian_matrix}.
Suppose that, for some $a_0,M>0$ and some
nonnegative integer $K$,
\begin{align}
    f_Y(y)&\le Ma_0,\qquad y\in\bbR,\\
    |\supp(P_X)\cap W|&\le K.
\end{align}
Then, for every integer $n\ge K$ and
$1\le r\le n+1-K$, we have that
\begin{align}
    &\frac{1}{2La_0^2}
    \int_W(f_Y(y)-a_0)^2\rmd y
    \ge
    \frac{lr}{(2n+1)(n+1)L}
    \rme^{-\frac{\kappa\pi^2n^2}{l^2}}
    [1-\varepsilon_1-\varepsilon_2]_+^2,
    \label{eq:local_best_approximation}
\end{align}
where $\varepsilon_1$, $\varepsilon_2$, and $\kappa$
are as defined in
Proposition~\ref{prop:three_term_bound}.
\end{corollary}

\begin{proof}
By Lemma~\ref{lem:moment_properties}, we have that
\begin{equation}
    {\rm rank}(T_{n,W}^{(w)})
    \le|\supp(P_X)\cap W|\le K.
\end{equation}
Consequently, since $r\le n+1-K$, the $r$ smallest
eigenvalues of $T_{n,W}^{(w)}$ are zero.
Therefore,
\begin{equation}
    \cD_r(T_{n,W}^{(w)};2la_0)=1.
\end{equation}

Applying Proposition~\ref{prop:three_term_bound}
with
\begin{equation}
    \eta^2=\frac{1}{2La_0^2}
    \int_W(f_Y(y)-a_0)^2\rmd y,
\end{equation}
we arrive at
\begin{equation}
    1\le\varepsilon_1+\varepsilon_2+
    \eta\sqrt{\frac{(2n+1)(n+1)L}{lr}}
    \rme^{\frac{\kappa n^2\omega^2}{2}}.
\end{equation}
Rearranging the above inequality, taking the
positive part and squaring, and using the fact
that $\omega=\pi/l$ concludes the proof.
\end{proof}

It is instructive to compare the result in
Corollary~\ref{cor:local_best_approximation}
with the best approximation result in
\eqref{eq:past_best_approximation}.
To this end, consider the following two choices
of the parameters $n$ and $r$:
\begin{itemize}
    \item Setting $n=2K$ and $r=K+1$, we arrive at
    \begin{align}
        &\frac{1}{2La_0^2}
        \int_W(f_Y(y)-a_0)^2\rmd y\ge
        \frac{l(K+1)}{(4K+1)(2K+1)L}
        \rme^{-\frac{4\kappa\pi^2K^2}{l^2}}
        [1-\varepsilon_1-\varepsilon_2]_+^2.
    \end{align}
    This choice most closely resembles the
    construction used in
    \cite[Thm.~2]{improvedBoundsGaussianAmplitude}.

    \item Setting $n=K$ and $r=1$, we arrive at
    \begin{align}
        &\frac{1}{2La_0^2}
        \int_W(f_Y(y)-a_0)^2\rmd y\ge
        \frac{l}{(2K+1)(K+1)L}
        \rme^{-\frac{\kappa\pi^2K^2}{l^2}}
        [1-\varepsilon_1-\varepsilon_2]_+^2.
        \label{eq:local_best_approximation_special}
    \end{align}
    This choice improves the exponential factor
    at the expense of a smaller polynomial
    prefactor, before accounting for the
    localization errors.
\end{itemize}
In both bounds, $\varepsilon_1$ and $\varepsilon_2$
are evaluated at the corresponding choices of
$n$ and $r$.

Similarly to \eqref{eq:past_best_approximation},
the exponential factor in
\eqref{eq:local_best_approximation_special}
is governed by the ratio of the number of
support points to the length scale of the
approximation interval.
The additional terms $\varepsilon_1$ and
$\varepsilon_2$ arise from the localization
of the approximation problem.

The lower bound in
\eqref{eq:local_best_approximation_special}
is particularly useful in the regime where
$l/L\to1$ and $\varepsilon_1+\varepsilon_2=o(1)$.
In this regime, ignoring polynomial factors,
the approximation error is lower-bounded by
a term of the form
\begin{equation}
    \rme^{-\frac{\kappa\pi^2K^2}{L^2}(1+o(1))}.
\end{equation}

On the other hand, by
Theorem~\ref{thm:exponential_approximation},
we know that the approximation error of the
optimal output pdf in the interior of $[-A,A]$
is upper-bounded by an exponentially small
quantity in $A^{2/3}$.
Comparing the exponential factors in these
two bounds suggests that the number of support
points within an interval of length $2L$
should be at least of order
\begin{equation}
    K\ge \Omega(LA^{1/3}),
\end{equation}
provided that the localization errors are
sufficiently small and the polynomial factors
are negligible relative to the exponential
terms.

In the next subsection, we make this argument
precise and establish the local cardinality
bounds in Theorem~\ref{thm:local_cardinality_bound}.

\subsection{Proof of Theorem~\ref{thm:local_cardinality_bound}}
\label{sec:proof_main_lower_bound}

\begin{proof}
Recall that $L=A^{2/3}$ and that $\delta\le u_i\le1$
for every $i=1,\ldots,N$.
Fix $\alpha$ and $\sigma>1$ such that
\begin{equation}
    \kappa\beta<\alpha<
    \left(\frac{4c_2}{c_1}\right)^{-1/3},
    \qquad
    \kappa=\frac{\sigma^2}{\sigma^2-1}.
    \label{eq:local_alpha_beta_condition}
\end{equation}
Note that such a choice is always possible since
$\kappa\to1$ as $\sigma\to\infty$.

The idea of the proof is to compare the upper bound
on the approximation error established in
Theorem~\ref{thm:exponential_approximation}
with the lower bound established in
Corollary~\ref{cor:local_best_approximation}.

\medskip
\noindent\textit{Upper bound on the approximation error:}
By Theorem~\ref{thm:exponential_approximation},
for all sufficiently large $A$, we have that
\begin{align}
    \frac{1}{2L(c^\star)^2}
    \int_{W_i}(f_{Y^\star}(y)-c^\star)^2\rmd y
    &\le\frac{K_\alpha}{2L}
    \rme^{-\alpha A^{2/3}u_i}\\
    &=\eta_i^2,
    \label{eq:local_approximation}
\end{align}
where
\begin{equation}
    \eta_i=\sqrt{\frac{K_\alpha}{2L}}
    \rme^{-\frac{\alpha}{2}A^{2/3}u_i}.
    \label{eq:local_eta}
\end{equation}

\medskip
\noindent\textit{Lower bound on the approximation error:}
Suppose that
\begin{equation}
    |\supp(P_{X^\star})\cap W_i|\le n_i,
\end{equation}
where
\begin{equation}
    n_i=\left\lfloor
    \frac{A}{\pi}\sqrt{\beta u_i}
    \right\rfloor.
\end{equation}
We will show that this assumption is incompatible
with the upper bound in \eqref{eq:local_approximation}
for all sufficiently large $A$.

To this end, let
\begin{align}
    \tau&=\sigma\sqrt{\alpha+1}A^{1/3},\\
    l&=L-\tau.
    \label{eq:local_parameter_selection}
\end{align}
For all sufficiently large $A$, we have that
$1\le l<L$. Moreover,
\begin{equation}
    l=A^{2/3}(1+o(1)),\qquad n_i=O(A),
\end{equation}
uniformly in $i$.
Consequently,
\begin{align}
    \frac{\pi^2n_i^2}{l^2}
    &\le\frac{A^2}{l^2}\beta u_i\\
    &=\beta u_i A^{2/3}(1+o(1)),
    \label{eq:local_frequency_bound}
\end{align}
where the $o(1)$ term is independent of $i$.

Recall also that, by \eqref{eq:optimal_density_upper},
$f_{Y^\star}(y)\le\rme c^\star$ for every
$y\in\bbR$.
Thus, applying Corollary~\ref{cor:local_best_approximation}
with $a_0=c^\star$, $M=\rme$, $K=n_i$,
$n=n_i$, $r=1$, and window center $x_0=x_i+L$,
we arrive at
\begin{align}
    &\frac{1}{2L(c^\star)^2}
    \int_{W_i}(f_{Y^\star}(y)-c^\star)^2\rmd y
    \ge
    \frac{l}{(2n_i+1)(n_i+1)L}
    \rme^{-\frac{\kappa\pi^2n_i^2}{l^2}}
    [1-\varepsilon_1-\varepsilon_2]_+^2,
    \label{eq:local_approximation_lower}
\end{align}
where
\begin{align}
    \varepsilon_1
    &=(n_i+1)
    \frac{Q(\tau/\sigma)}{2lc^\star},\\
    \varepsilon_2
    &=(1+\rme)\sqrt{(2n_i+1)(n_i+1)}
    \frac{s}{l}\phi\left(\frac{\tau}{s}\right)
    \rme^{\frac{\kappa\pi^2n_i^2}{2l^2}},
\end{align}
and $s=\sqrt{\sigma^2-1}$.

We next show that the localization errors
$\varepsilon_1$ and $\varepsilon_2$ converge
to zero uniformly in $i$.

To bound $\varepsilon_1$, recall that, by
Lemma~\ref{lem:capacity_bounds},
$1/c^\star=O(A)$. Consequently,
\begin{align}
    \varepsilon_1
    &=O\left(
    A^{4/3}
    Q(\sqrt{\alpha+1}A^{1/3})
    \right)\\
    &=O\left(
    A^{4/3}
    \rme^{-\frac{\alpha+1}{2}A^{2/3}}
    \right),
    \label{eq:local_epsilon_1}
\end{align}
where the last equality follows from the Gaussian
tail bound.

To bound $\varepsilon_2$, note that
\begin{equation}
    \frac{\tau^2}{s^2}
    =\kappa(\alpha+1)A^{2/3}.
\end{equation}
Consequently, using \eqref{eq:local_frequency_bound},
we have that
\begin{align}
    \varepsilon_2
    &=O\left(
    A^{1/3}
    \exp\left(
    -\frac{\kappa}{2}
    \left(\alpha+1-\beta u_i(1+o(1))\right)
    A^{2/3}
    \right)\right)\\
    &=O\left(
    A^{1/3}
    \rme^{-\frac{\kappa}{2}A^{2/3}}
    \right),
    \label{eq:local_epsilon_2}
\end{align}
where the last equality follows from
$u_i\le1$ and $\beta<\alpha$.

Combining \eqref{eq:local_epsilon_1} and
\eqref{eq:local_epsilon_2}, we have that
\begin{equation}
    [1-\varepsilon_1-\varepsilon_2]_+^2=1+o(1),
\end{equation}
uniformly in $i$.

Therefore, using \eqref{eq:local_frequency_bound}
in \eqref{eq:local_approximation_lower}, we arrive at
\begin{align}
    &\frac{1}{2L(c^\star)^2}
    \int_{W_i}(f_{Y^\star}(y)-c^\star)^2\rmd y
    \ge
    \frac{c_0}{A^2}
    \rme^{-\kappa\beta u_i A^{2/3}(1+o(1))},
    \label{eq:local_approximation_lower_asymptotic}
\end{align}
for some constant $c_0>0$, independent of $A$ and $i$,
and all sufficiently large $A$.

\medskip
\noindent\textit{Comparison of the approximation bounds:}
Combining \eqref{eq:local_approximation} and
\eqref{eq:local_approximation_lower_asymptotic},
we arrive at
\begin{equation}
    \frac{c_0}{A^2}
    \rme^{-\kappa\beta u_i A^{2/3}(1+o(1))}
    \le
    \frac{K_\alpha}{2A^{2/3}}
    \rme^{-\alpha u_i A^{2/3}}.
\end{equation}
Rearranging the above inequality gives
\begin{align}
    1
    &\le\frac{K_\alpha}{2c_0}A^{4/3}
    \rme^{-(\alpha-\kappa\beta(1+o(1)))
    u_i A^{2/3}}\\
    &\le\frac{K_\alpha}{2c_0}A^{4/3}
    \rme^{-\frac{\delta}{2}
    (\alpha-\kappa\beta)A^{2/3}}\\
    &=o(1), \label{eq:contradiction}
\end{align}
where the second inequality follows from the fact
that $u_i\ge\delta$ and $\alpha>\kappa\beta$,
and holds for all sufficiently large $A$,
uniformly in $i$.

Clearly, \eqref{eq:contradiction} is a contradiction.
Consequently, for all sufficiently large $A$
and every $i=1,\ldots,N$, we have that
\begin{align}
    |\supp(P_{X^\star})\cap W_i|
    &\ge n_i+1\\
    &\ge\frac{A}{\pi}\sqrt{\beta u_i},
\end{align}
which concludes the proof.
\end{proof}

\section{Conclusion}
\label{sec:conclusion}

This work has shown that the cardinality of the support
of the capacity-achieving input distribution of the
amplitude-constrained AWGN channel grows at least as
fast as $A^{4/3}$, where $A$ is the input amplitude constraint. We have provided two proofs of this
result, both of which rely on the exponential flatness
of the optimal output pdf. The first proof uses the
spectral properties of localized Toeplitz moment matrices
to establish local lower bounds on the number of support
points, whereas the second proof uses Gaussian
deconvolution to establish upper bounds on the individual
probability masses of the optimal input distribution.
Interestingly, both approaches yield the same asymptotic
lower bound, including the same multiplicative constant.
Closing the gap between the new lower bound of order
$A^{4/3}$ and the existing upper bound of order $A^2$
on the support cardinality of the optimal input
distribution remains an important open problem.

\section{Statement on the Use of Artificial Intelligence}
\label{sec:AI_disclosure}

On October 10, 2026, the first author, a high school student
from Indonesia, contacted us, the last two authors,
to share contributions he had made to three research
topics on which we had been working. The present
paper concerns one of these topics.

The original manuscript and its proofs were compiled
with the aid of artificial intelligence (AI).
In the course of reviewing this work, all three authors
have revised the manuscript with the aim of making
the mathematical arguments more accessible and easier
to verify. In particular, we have reorganized the
presentation, subdivided the proofs into intermediate
results, and added explanations of the underlying
arguments.

Moreover, some of the results in the original manuscript
have been established using different proof techniques.
In particular, the local lower bounds on the number of
support points in Theorem~\ref{thm:local_cardinality_bound}
are now established using the spectral properties of
localized Toeplitz moment matrices. One motivation for
this alternative proof was to establish a more direct
connection with the techniques previously used to
derive global cardinality bounds in
\cite{improvedBoundsGaussianAmplitude}.

The present manuscript also contains new results
and proofs. In particular, Lemma~\ref{lem:Gaussian_deconvolution},
Proposition~\ref{prop:local_probability_mass_bound},
and the resulting second proof of
Theorem~\ref{thm:main} were not included in the original
manuscript. These additions build on an approach
that the last two authors had previously explored but
subsequently abandoned due to the lack of a sufficiently
strong approximation bound on the optimal output pdf.
The exponential flatness result in the original
manuscript provided the missing ingredient that
allowed us to revisit and complete this approach.

All three authors take responsibility
for the mathematical results and the content of
the present manuscript.

\appendices

\section{Proof of Lemma~\ref{lem:Gaussian_commutator}}
\label{app:Gaussian_commutator}

Throughout this appendix, we use the notation
$\|f\|_{2,W}=\|f\|_{L^2(W)}$ and
$\|f\|_2=\|f\|_{L^2(\bbR)}$.

\begin{proof}
For notational convenience, let
\begin{equation}
    \gamma=\frac{\Lambda}{2A^2},
    \qquad
    \chi(y)=\chi_\Lambda(y)
    =\rme^{2\gamma(A^2-y^2)}.
\end{equation}
Moreover, define the signed measure $\nu$ and the
family of functions $H_t$, $t>0$, as
\begin{equation}
    \rmd\nu(x)=\chi^{1/2}(x)\rmd\mu(x),
    \qquad H_t=\phi_{\sqrt{t}}*\nu.
\end{equation}

\medskip
\noindent\textit{Gaussian conjugation:}
Let
\begin{align}
    V_+(y)&=\chi^{-1/2}(y)(\phi*(\chi\mu))(y),\\
    V_-(y)&=\chi^{1/2}(y)(\phi*\mu)(y).
\end{align}
By the definition of $R_\chi$, we have that
\begin{equation}
    \chi^{-1/2}(y)R_\chi(y)=V_+(y)-V_-(y).
    \label{eq:weighted_R_representation}
\end{equation}
Consequently, it suffices to control the difference
between $V_+$ and $V_-$.

By completing the square, we have that
\begin{align}
    V_\pm(y)
    &=\int_{-A}^A
    \rme^{\pm\gamma(y^2-x^2)}
    \phi(y-x)\rmd\nu(x)\\
    &=\sqrt{t_\pm}\rme^{2\gamma^2t_\pm y^2}
    H_{t_\pm}(t_\pm y),
    \label{eq:Gaussian_conjugation}
\end{align}
where
\begin{equation}
    t_\pm=\frac{1}{1\pm2\gamma}.
\end{equation}
Since $\Lambda=o(A)$, we have that
\begin{align}
    t_\pm&=1+o(1),\\
    \Delta:=t_--t_+
    &=\frac{4\gamma}{1-4\gamma^2}\\
    &=\frac{2\Lambda}{A^2}(1+o(1)).
    \label{eq:Delta_asymptotic}
\end{align}

\medskip
\noindent\textit{Bounds on the derivatives of $H_t$:}
We next establish bounds on the $L^2$ norms of
$H_t$ and its derivatives in terms of the $L^2$
norm of $H_{t_-}$.

Let
\begin{equation}
    \widehat{\nu}(\omega)
    =\int_{\bbR}\rme^{-\rmi\omega x}\rmd\nu(x)
\end{equation}
denote the Fourier transform of $\nu$.
By the definition of $\nu$, we have that
\begin{align}
    |\widehat{\nu}(\omega)|
    &\le\|\nu\|_{\rm TV}\\
    &\le\rme^{\Lambda/2}\|\mu\|_{\rm TV},
    \label{eq:Fourier_TV_bound}
\end{align}
where the last inequality follows from the fact
that $\chi(y)\le\rme^\Lambda$ for every $y\in\bbR$.

By Plancherel's identity, for every
$t\in[t_+,t_-]$ and $j=0,1,2$, we have that
\begin{align}
    \|H_t^{(j)}\|_2^2
    &=\frac{1}{2\pi}\int_{\bbR}
    \omega^{2j}\rme^{-t\omega^2}
    |\widehat{\nu}(\omega)|^2\rmd\omega\\
    &\le
    \Omega_A^{2j}\rme^{\Delta\Omega_A^2}
    \|H_{t_-}\|_2^2
    \nonumber\\
    &\quad+
    \frac{\rme^\Lambda\|\mu\|_{\rm TV}^2}{2\pi}
    \int_{|\omega|>\Omega_A}
    \omega^{2j}\rme^{-t_+\omega^2}\rmd\omega,
    \label{eq:Fourier_derivative_split}
\end{align}
where the inequality follows by splitting the
integral at $\Omega_A$ and using
\eqref{eq:Fourier_TV_bound}.

Let us choose
\begin{equation}
    \Omega_A=\sqrt{\Lambda+8\log A}.
\end{equation}
Since $\log A=o(\Lambda)$ and $\Lambda=o(A)$,
we have that
\begin{align}
    \Omega_A^2&=\Lambda(1+o(1)),\\
    \Delta\Omega_A^2&=o(1),\\
    t_+\Omega_A^2&=\Lambda+8\log A+o(1).
\end{align}

To control the second term in
\eqref{eq:Fourier_derivative_split}, note that,
for every $\Omega\ge1$, $t\ge1/2$, and $j=0,1,2$,
\begin{align}
    \int_{|\omega|>\Omega}
    \omega^{2j}\rme^{-t\omega^2}\rmd\omega
    &\quad=2\int_0^\infty
    (\Omega+u)^{2j}
    \rme^{-t(\Omega+u)^2}\rmd u\\
    &\quad\le
    2\Omega^{2j}\rme^{-t\Omega^2}
    \int_0^\infty(1+u)^{2j}
    \rme^{-u^2/2}\rmd u\\
    &\quad=O\left(
    \Omega^{2j}\rme^{-t\Omega^2}
    \right),
\end{align}
where the implicit constant is independent
of $\Omega$ and $t$.

Consequently,
\begin{align}
    \rme^\Lambda
    \int_{|\omega|>\Omega_A}
    \omega^{2j}\rme^{-t_+\omega^2}\rmd\omega
    &=O\left(
    \Omega_A^{2j}
    \rme^{\Lambda-t_+\Omega_A^2}
    \right)\\
    &=O(A^{-6}),
\end{align}
where the last equality follows from
$\Omega_A^2=o(A)$ and
$t_+\Omega_A^2=\Lambda+8\log A+o(1)$.

Substituting these bounds into
\eqref{eq:Fourier_derivative_split}, we arrive at
\begin{align}
    \|H_t^{(j)}\|_2^2
    &\le(1+o(1))\Lambda^j\|H_{t_-}\|_2^2
    +O\left(A^{-6}\|\mu\|_{\rm TV}^2\right).
\end{align}
Taking square roots and using the fact that
$\Lambda\to\infty$, we obtain
\begin{equation}
    \|H_t^{(j)}\|_2
    \le(1+o(1))\Lambda^{j/2}
    \left(\|H_{t_-}\|_2+
    \frac{\|\mu\|_{\rm TV}}{A}\right),
    \label{eq:Fourier_derivative_bound}
\end{equation}
uniformly over $t\in[t_+,t_-]$ and $j=0,1,2$.
In particular, the $o(1)$ term is independent
of $\mu$.

\medskip
\noindent\textit{Bound on $V_+-V_-$:}
We are now ready to control the difference between
$V_+$ and $V_-$. To this end, define
\begin{equation}
    G_t(y)=\sqrt{t}\rme^{2\gamma^2ty^2}H_t(ty).
\end{equation}
By \eqref{eq:Gaussian_conjugation}, we have that
$V_\pm=G_{t_\pm}$.

Since the Gaussian kernel satisfies the heat
equation, we have that
\begin{equation}
    \frac{\partial}{\partial t}H_t(y)
    =\frac{1}{2}H_t''(y),
\end{equation}
where differentiation under the integral is
justified by the finiteness of $\nu$.

Consequently, differentiating $G_t$ with respect
to $t$, we obtain
\begin{align}
    \partial_tG_t(y)
    &=\sqrt{t}\rme^{2\gamma^2ty^2}
    \Bigg(
    \left(\frac{1}{2t}+2\gamma^2y^2\right)H_t(ty)
    +\frac{1}{2}H_t''(ty)+yH_t'(ty)
    \Bigg).
\end{align}
Since $t=1+o(1)$ uniformly over $[t_+,t_-]$
and $\gamma^2A^2=o(1)$, we have that
\begin{align}
    \|\partial_tG_t\|_{2,[-A,A]}
    &\le(1+o(1))\left(
    \frac{1}{2}\|H_t\|_2
    +\frac{1}{2}\|H_t''\|_2
    +A\|H_t'\|_2
    \right)\\
    &\le(1+o(1))
    \left(\frac{1}{2}+\frac{\Lambda}{2}
    +A\sqrt{\Lambda}\right)
    \left(\|H_{t_-}\|_2+
    \frac{\|\mu\|_{\rm TV}}{A}\right)\\
    &=(1+o(1))A\sqrt{\Lambda}
    \left(\|H_{t_-}\|_2+
    \frac{\|\mu\|_{\rm TV}}{A}\right),
\end{align}
where the first inequality follows by a change
of variables; the second inequality follows from
\eqref{eq:Fourier_derivative_bound}; and the last
equality follows from the fact that $\Lambda=o(A)$.

Consequently, by Minkowski's inequality, we have that
\begin{align}
    \|V_+-V_-\|_{2,[-A,A]}
    &\le\int_{t_+}^{t_-}
    \|\partial_tG_t\|_{2,[-A,A]}\rmd t\\
    &\le(1+o(1))A\Delta\sqrt{\Lambda}
    \left(\|H_{t_-}\|_2+
    \frac{\|\mu\|_{\rm TV}}{A}\right)\\
    &=(2+o(1))\frac{\Lambda^{3/2}}{A}
    \left(\|H_{t_-}\|_2+
    \frac{\|\mu\|_{\rm TV}}{A}\right),
    \label{eq:weighted_commutator_estimate}
\end{align}
where the last equality follows from
\eqref{eq:Delta_asymptotic}.

Finally, by \eqref{eq:Gaussian_conjugation},
we have that
\begin{align}
    \|V_-\|_2^2
    &=t_-\int_{\bbR}\rme^{4\gamma^2t_-y^2}
    |H_{t_-}(t_-y)|^2\rmd y\\
    &\ge t_-\int_{\bbR}
    |H_{t_-}(t_-y)|^2\rmd y\\
    &=\|H_{t_-}\|_2^2.
\end{align}
Therefore, using
\eqref{eq:weighted_R_representation} and
\eqref{eq:weighted_commutator_estimate}, we arrive at
\begin{align}
    \|\chi^{-1/2}R_\chi\|_{2,[-A,A]}
    &=\|V_+-V_-\|_{2,[-A,A]}\\
    &\le(2+o(1))\frac{\Lambda^{3/2}}{A}
    \left(
    \|\chi^{1/2}(\phi*\mu)\|_2
    +\frac{\|\mu\|_{\rm TV}}{A}
    \right),
\end{align}
where we have used the definition of $V_-$.

Since all the asymptotic estimates above are
independent of $\mu$, this concludes the proof.

\end{proof}

\section{Proof of Proposition~\ref{prop:three_term_bound}}
\label{app:prop:three_term_bound}

\begin{proof}
Without loss of generality, assume that $x_0=0$.
By the variational characterization of the sum of the
$r$ smallest eigenvalues of a Hermitian matrix \eqref{eq:Ky_Fan_variational},
we have that
\begin{equation}
    \cD_r(T_{n,W}^{(w)};2la_0)
    =
    \sup_{\substack{\Pi^2=\Pi=\Pi^*\\
    {\rm rank}(\Pi)=r}}
    \left[
    1-\frac{\Tr(\Pi T_{n,W}^{(w)})}{2la_0r}
    \right]_+.
    \label{eq:variational_discrepancy_local}
\end{equation}
Fix an orthogonal projection matrix $\Pi$ of rank $r$
and let
\begin{equation}
    Q_\Pi(t)=v_n(t)^*\Pi v_n(t)
    =\sum_{j=-n}^n q_j\rme^{\rmi j\omega t}.
\end{equation}
Since $0\preceq\Pi\preceq I_{n+1}$, we have that
\begin{equation}
    0\le Q_\Pi(t)\le n+1.
    \label{eq:Q_pointwise}
\end{equation}
Moreover, by the orthogonality of the complex
exponentials on $[-l,l]$,
\begin{equation}
    \frac{1}{2l}\int_{-l}^l Q_\Pi(t)\rmd t
    =\Tr(\Pi)=r.
\end{equation}
Consequently,
\begin{align}
    \sum_{j=-n}^n|q_j|^2
    &=\frac{1}{2l}\int_{-l}^l Q_\Pi^2(t)\rmd t\\
    &\le\frac{n+1}{2l}
    \int_{-l}^l Q_\Pi(t)\rmd t\\
    &=(n+1)r,
    \label{eq:Q_l2}
\end{align}
where the inequality follows from
\eqref{eq:Q_pointwise}.
Thus, by the Cauchy--Schwarz inequality,
\begin{equation}
    \sum_{j=-n}^n|q_j|
    \le\sqrt{(2n+1)(n+1)r}.
    \label{eq:Q_l1}
\end{equation}

\medskip
\noindent\textit{Construction of the inverse Gaussian
convolution:}
For every $\nu\in\bbR$, define
\begin{equation}
    G_\nu(y)=
    \rme^{\frac{\kappa\nu^2}{2}}
    \int_{-l}^l
    \phi_s(y-t)
    \rme^{\rmi\nu(t+\kappa(y-t))}\rmd t.
    \label{eq:Gnu_definition}
\end{equation}
We first show that
\begin{equation}
    (\phi*G_\nu)(x)=w(x)\rme^{\rmi\nu x}.
    \label{eq:Gnu_convolution}
\end{equation}
To this end, recall that $s^2=\sigma^2-1$ and
$\kappa=\sigma^2/s^2$. By completing the square,
we have that
\begin{align}
    \phi(x-y)\phi_s(y-t)
    &=
    \phi_\sigma(x-t)
    \phi_{s/\sigma}
    \left(y-t-\frac{x-t}{\kappa}\right).
\end{align}
Consequently, using the characteristic function of
a Gaussian random variable, we obtain
\begin{align}
    &\int_{\bbR}
    \phi(x-y)\phi_s(y-t)
    \rme^{\rmi\nu(t+\kappa(y-t))}\rmd y
  =
    \phi_\sigma(x-t)
    \rme^{\rmi\nu x}
    \rme^{-\frac{\kappa\nu^2}{2}}.
\end{align}
Substituting the above identity into
\eqref{eq:Gnu_definition} and applying Fubini's theorem,
we arrive at
\begin{align}
    (\phi*G_\nu)(x)
    &=\rme^{\rmi\nu x}
    \int_{-l}^l\phi_\sigma(x-t)\rmd t\\
    &=\rme^{\rmi\nu x}w(x),
\end{align}
which establishes \eqref{eq:Gnu_convolution}.

Next, define
\begin{equation}
    G_\Pi(y)=\sum_{j=-n}^n q_jG_{j\omega}(y).
\end{equation}
By \eqref{eq:Gnu_convolution}, we have that
\begin{equation}
    \phi*G_\Pi=wQ_\Pi.
    \label{eq:G_convolution}
\end{equation}
Moreover, by taking the absolute value in
\eqref{eq:Gnu_definition}, we obtain
\begin{equation}
    |G_\nu(y)|
    \le\rme^{\frac{\kappa\nu^2}{2}}
    (\mathbf{1}_{[-l,l]}*\phi_s)(y).
    \label{eq:Gnu_bound}
\end{equation}
Therefore, using \eqref{eq:Q_l1}, we arrive at
\begin{align}
    |G_\Pi(y)|
    &\le\sum_{j=-n}^n|q_j||G_{j\omega}(y)|\\
    &\le
    \sqrt{(2n+1)(n+1)r}
    \rme^{\frac{\kappa n^2\omega^2}{2}}
    (\mathbf{1}_{[-l,l]}*\phi_s)(y).
    \label{eq:G_pointwise}
\end{align}
In particular, $G_\Pi\in L^1(\bbR)\cap L^2(\bbR)$.
Furthermore, since $Q_\Pi$ is real-valued,
$q_{-j}=\overline{q_j}$ and
$G_{-j\omega}=\overline{G_{j\omega}}$.
Thus, $G_\Pi$ is real-valued.

\medskip
\noindent\textit{Three-term decomposition:}
Using the definition of $T_{n,W}^{(w)}$ and the identity
\begin{equation}
    \int_{\bbR}w(t)v_n(t)v_n(t)^*\rmd t
    =2lI_{n+1},
\end{equation}
we have that
\begin{align}
    &2la_0r-\Tr(\Pi T_{n,W}^{(w)})\nonumber\\
    &\quad=
    a_0\int_{\bbR}w(x)Q_\Pi(x)\rmd x
    -\int_W w(x)Q_\Pi(x)\rmd P_X(x)\\
    &\quad=
    \int_{\bbR}G_\Pi(y)(a_0-f_Y(y))\rmd y
    +\int_{W^c}w(x)Q_\Pi(x)\rmd P_X(x)
    \label{eq:three_term_identity_a}\\
    &\quad\le
    \underbrace{
    \int_{W^c}w(x)Q_\Pi(x)\rmd P_X(x)
    }_{J_1}\nonumber\\
    &\qquad+
    \underbrace{
    \int_{W^c}|G_\Pi(y)||a_0-f_Y(y)|\rmd y
    }_{J_2}\nonumber\\
    &\qquad+
    \underbrace{
    \int_W|G_\Pi(y)||a_0-f_Y(y)|\rmd y
    }_{J_3},
    \label{eq:three_term_identity}
\end{align}
where \eqref{eq:three_term_identity_a} follows from
\eqref{eq:G_convolution} and Fubini's theorem.
We next bound each of these three terms.

\medskip
\noindent\textit{Bound on $J_1$:}
For every $|x|\ge L$, we have that
\begin{equation}
    w(x)=\int_{-l}^l\phi_\sigma(x-t)\rmd t
    \le Q\left(\frac{\tau}{\sigma}\right).
\end{equation}
Consequently, using \eqref{eq:Q_pointwise}, we obtain
\begin{align}
    J_1
    &\le(n+1)
    Q\left(\frac{\tau}{\sigma}\right)\\
    &=2la_0r\varepsilon_1.
    \label{eq:J1_bound}
\end{align}

\medskip
\noindent\textit{Bound on $J_2$:}
Note that
\begin{align}
    \int_{W^c}
    (\mathbf{1}_{[-l,l]}*\phi_s)(y)\rmd y
    &=2\int_{-l}^l
    Q\left(\frac{L-t}{s}\right)\rmd t\\
    &\le2s\int_{\tau/s}^\infty
    Q(u)\rmd u\\
    &\le2s\phi\left(\frac{\tau}{s}\right),
    \label{eq:Gaussian_tail_integral}
\end{align}
where the last inequality follows from the identity
\begin{equation}
    \int_b^\infty Q(u)\rmd u
    =\phi(b)-bQ(b),
    \qquad b\ge0.
\end{equation}
Consequently, using the assumption that $f_Y\le Ma_0$,
we arrive at
\begin{align}
    J_2
    &\le(1+M)a_0\int_{W^c}|G_\Pi(y)|\rmd y\\
    &\le2(1+M)a_0s
    \sqrt{(2n+1)(n+1)r}
    \phi\left(\frac{\tau}{s}\right)
    \rme^{\frac{\kappa n^2\omega^2}{2}}\\
    &=2la_0r\varepsilon_2,
    \label{eq:J2_bound}
\end{align}
where the second inequality follows from
\eqref{eq:G_pointwise} and
\eqref{eq:Gaussian_tail_integral}.

\medskip
\noindent\textit{Bound on $J_3$:}
By the Cauchy--Schwarz inequality and the assumption
on the approximation error over $W$, we have that
\begin{align}
    J_3
    &\le\|G_\Pi\|_2
    \left(\int_W(a_0-f_Y(y))^2\rmd y\right)^{1/2}\\
    &\le\sqrt{2L}\eta a_0\|G_\Pi\|_2.
    \label{eq:J3_intermediate}
\end{align}
To bound $\|G_\Pi\|_2$, note that, by Young's
convolution inequality,
\begin{align}
    \|\mathbf{1}_{[-l,l]}*\phi_s\|_2
    &\le\|\mathbf{1}_{[-l,l]}\|_2\|\phi_s\|_1\\
    &=\sqrt{2l}.
\end{align}
Combining the above inequality with
\eqref{eq:G_pointwise}, we obtain
\begin{equation}
    \|G_\Pi\|_2
    \le\sqrt{2l(2n+1)(n+1)r}
    \rme^{\frac{\kappa n^2\omega^2}{2}}.
    \label{eq:G_l2_bound}
\end{equation}
Consequently, substituting \eqref{eq:G_l2_bound}
into \eqref{eq:J3_intermediate}, we arrive at
\begin{align}
    J_3
    &\le2\eta a_0
    \sqrt{Ll(2n+1)(n+1)r}
    \rme^{\frac{\kappa n^2\omega^2}{2}}\\
    &=2la_0r\varepsilon_3.
    \label{eq:J3_bound}
\end{align}

Finally, substituting \eqref{eq:J1_bound},
\eqref{eq:J2_bound}, and \eqref{eq:J3_bound}
into \eqref{eq:three_term_identity}, we obtain
\begin{equation}
    \left[
    1-\frac{\Tr(\Pi T_{n,W}^{(w)})}{2la_0r}
    \right]_+
    \le\varepsilon_1+\varepsilon_2+\varepsilon_3.
\end{equation}
Taking the supremum over all orthogonal projection
matrices $\Pi$ of rank $r$ and using
\eqref{eq:variational_discrepancy_local} concludes the proof.
\end{proof}

\bibliographystyle{IEEEtran}
\bibliography{refs_arxiv}

\end{document}